\documentclass[journal,10pt]{IEEEtran}
\makeatletter
\def\endthebibliography{%
    \def\@noitemerr{\@latex@warning{Empty `thebibliography' environment}}%
    \endlist
}
\makeatother

\usepackage{cite}

\usepackage[pdftex]{graphicx}
\usepackage[caption=false,font=footnotesize]{subfig}

\usepackage{amsmath}
\usepackage{mathtools, cuted}
\usepackage{amssymb}
\usepackage{bm}
\usepackage{mathrsfs}
\usepackage{breqn}

\usepackage{pifont}
\usepackage{xcolor}
\usepackage{url}
\usepackage{lettrine}
\usepackage{lipsum}
\usepackage{siunitx}
\usepackage{soul}
\usepackage{array}
\usepackage[inline]{enumitem}
\usepackage{epsfig}
\usepackage{filecontents}
\usepackage{booktabs}

\usepackage{algpseudocode}
\usepackage{algorithm, tabularx}
\usepackage{multirow}
\newcolumntype{L}[1]{>{\raggedright\let\newline\\\arraybackslash\hspace{0pt}}m{#1}}
\newcolumntype{C}[1]{>{\centering\let\newline\\\arraybackslash\hspace{0pt}}m{#1}}
\newcolumntype{R}[1]{>{\raggedleft\let\newline\\\arraybackslash\hspace{0pt}}m{#1}}
\newlength{\maxwidth}

\makeatletter
\newcommand{\multiline}[1]{%
	\begin{tabularx}{\dimexpr\linewidth-\ALG@thistlm}[t]{@{}X@{}}
		#1
	\end{tabularx}
}
\makeatother
\algdef{SE}[SUBALG]{Indent}{EndIndent}{}{{\algorithmicend\ }}
\algtext*{Indent}
\algtext*{EndIndent}

\usepackage{amsthm}

\theoremstyle{remark}

\DeclareMathOperator*{\argmin}{\arg\min}
\DeclareMathOperator*{\argmax}{\arg\max}
\begin{document}

\title{FAS-Enabled RSMA with Tri-Hybrid Beamforming:\\An Energy-Efficiency Maximization Perspective}

\author{Hong-Bae Jeon,~\IEEEmembership{Member,~IEEE}, Hyesang Cho,~\IEEEmembership{Member,~IEEE}, and Hwanjin Kim,~\IEEEmembership{Member,~IEEE}
\thanks{H.-B. Jeon is with the School of Electronic Engineering, Soongsil University, Seoul, Korea (e-mail: hongbae08@ssu.ac.kr).}%
\thanks{H. Cho is with the Department of Electrical and Electronic Engineering,
Inha University, Incheon, South Korea (e-mail: hyesang@inha.ac.kr)}
\thanks{H. Kim is with the School of Electronics Engineering, Kyungpook National University, Daegu, Korea (e-mail: hwanjin@knu.ac.kr).}
}

\maketitle

\begin{abstract}
In this paper, we propose a fluid antenna system (FAS)-enabled rate-splitting multiple access (RSMA) framework with dynamic metasurface antenna (DMA)-based tri-hybrid beamforming for energy-efficient multi-user downlink transmission. The proposed architecture jointly exploits the tri-hybrid precoding at BS and FAS port selection at users, thereby improving spatial diversity and beamforming efficiency beyond conventional hybrid beamforming and fixed-position antenna designs. To capture the spatial correlation among closely spaced FAS ports, we adopt a variable block-correlation model and incorporate it into the system design. We formulate an energy-efficiency (EE) maximization problem by jointly optimizing the RSMA common-rate allocation, FAS port selection, digital/RF precoders, and Lorentzian-constrained DMA precoder. To solve the resulting highly non-convex problem, we develop a Dinkelbach-based alternating optimization (AO) framework, where each block is updated in a structured manner. Simulation results show that the proposed framework consistently outperforms conventional architectures, while achieving stable convergence and robust EE performance under various system configurations.
\end{abstract}


\IEEEpeerreviewmaketitle
\section{Introduction}
\label{sec:intro}
\IEEEPARstart{S}{ixth}-generation (6G) networks are expected to support a wide range of data-intensive and latency-critical applications, such as immersive services, intelligent and autonomous systems, digital twins, and non-terrestrial network (NTN)~\cite{ss6g, hjmapmag, hyoo, hkimcp}. To meet these stringent requirements, mmWave/sub-THz massive multiple-input-multiple-output (MIMO) systems have been widely regarded as a key enabling technology, since large antenna arrays can provide high beamforming gain and spatial multiplexing capability~\cite{mmsub, tutlsm, bjorn6G}. However, fully-digital MIMO becomes increasingly impractical as the array size grows, since each antenna requires a dedicated radio-frequency (RF) chain and high-speed data converter, resulting in excessive hardware complexity and power consumption~\cite{madc, heathjst}.

To address this issue, hybrid beamforming has emerged as a practical architecture for large-scale MIMO systems~\cite{jagmi, omp, heathjst}. By decomposing the beamforming operation into low-dimensional digital precoding and high-dimensional analog precoding, hybrid beamforming can substantially reduce the number of RF chains while maintaining performance close to that of fully-digital beamforming. Nevertheless, conventional hybrid beamforming still relies on numerous RF components, such as phase shifters, power dividers, and analog signal processing networks, whose cost, insertion loss, and power consumption become non-negligible in large-scale deployments~\cite{madc, tutlsm}. Therefore, although hybrid beamforming alleviates the RF chain bottleneck, it does not fully resolve the energy-efficiency (EE) and hardware-scalability challenges of the large-scale MIMO systems for 6G.

Recently, tri-hybrid beamforming has been introduced as a promising architecture to further enhance the EE/spectral-efficiency (SE) trade-off~\cite{trimimo, trimimo22}. Unlike conventional hybrid beamforming, which performs signal processing only in the digital and analog domains, tri-hybrid beamforming introduces an additional electromagnetic (EM)-domain precoding layer by leveraging reconfigurable antenna arrays or dynamic metasurface antenna (DMA)~\cite{dma1, dma33, dmavikas}. This additional EM-domain layer enables flexible manipulation of the radiation characteristics, thereby providing extra spatial degree-of-freedom (DoF) without proportionally increasing the number of RF chains. Consequently, tri-hybrid architectures can exploit a larger effective radiating aperture and improve spatial focusing capability with relatively low additional power consumption, making them attractive candidates for energy-efficient 6G and beyond multi-user MIMO systems.

Inspired by these advantages, recent attention has been directed toward the development of tri-hybrid beamforming architectures. In particular, the pioneering works in~\cite{trimimo, trimimo22} established the concept of tri-hybrid MIMO by introducing an additional EM-domain beamforming layer based on reconfigurable antenna structures. These works demonstrated that integrating EM-domain processing with conventional analog and digital beamforming can enhance the SE/EE trade-off while providing additional spatial DoF without proportionally increasing RF chain complexity. Building upon this framework, several recent studies have investigated practical tri-hybrid beamforming architectures and optimization algorithms. The authors in~\cite{tritimescale} proposed a tri-timescale beamforming framework for pattern-reconfigurable antenna arrays, where the EM- and RF-domain, and digital beamformers are optimized over different channel timescales to reduce pilot overhead and computational complexity. Meanwhile,~\cite{tripattern} investigated multi-user tri-hybrid precoding using pattern-reconfigurable antennas and developed practical weighted minimum-mean-squared-error (WMMSE)-based optimization under realistic hardware constraints. In~\cite{triholo}, the tri-hybrid architecture was further extended to holographic integrated-sensing-and-communication (ISAC) by integrating reconfigurable holographic surfaces as an EM-domain beamforming layer.

In~\cite{passperf}, a pinching antenna system (PASS)-enabled tri-hybrid beamforming was introduced for a promising EM-domain beamforming, which can mitigate severe path loss and blockage effects through dynamically reconfigurable pinching beamforming. Subsequently, fully-connected tri-hybrid PASS architectures were also investigated in~\cite{fcpass,wclpass}, where RF chains and waveguides are flexibly interconnected through analog phase-shifter networks to improve spatial DoF and hardware scalability. In addition, radiation-center reconfigurable antenna arrays were recently incorporated into tri-hybrid beamforming in~\cite{trirad}, where EM-domain beamforming was modeled as radiation-center selection for improving both SE/EE. Overall, these studies demonstrated that tri-hybrid beamforming is a promising architecture for achieving scalable and energy-efficient high-dimensional MIMO in 6G.

Despite these advantages, existing tri-hybrid beamforming studies still face several limitations. In particular, when the number of users exceeds the number of RF chains, conventional spatial division multiple access (SDMA)-based transmission becomes ineffective due to the insufficient spatial DoF available at the digital precoder, resulting in severe inter-user interference and degraded beamforming flexibility~\cite{alklf, hbyx}. To address this issue, rate-splitting multiple access (RSMA) has recently emerged as a promising transmission framework for overloaded MIMO systems~\cite{rsmajsac, rsmanet}. Using the insightful concept of a common stream, RSMA can actively control the interference and noise that a user experiences, finding the balance in between to achieve high performance. Recently, extensive research efforts have investigated the integration of RSMA into 6G. In particular, the authors in~\cite{jparkrsma} proposed a generalized power iteration (GPI)-based RSMA precoding framework for downlink MIMO, where the non-smooth common-rate constraint was approximated via the LogSumExp technique and reformulated as a nonlinear eigenvalue problem, significantly reducing the computational complexity compared to conventional CVX-based approaches. Building upon this framework,~\cite{rsmawcl} further developed a low-complexity max-min fairness (MMF) beamforming design for RSMA without relying on optimization toolboxes, demonstrating that RSMA can effectively enhance fairness and robustness under imperfect channel-state-information at the transmitter (CSIT). 

Furthermore, RSMA has recently been extended to hybrid precoding architectures for overloaded mmWave systems. In~\cite{hchotcom, hchomrm}, a group rate-splitting (GRS) framework was proposed for hybrid precoding systems, where users are grouped according to angular similarity and each group employs a dedicated common stream. This enables efficient transmission even when the number of users exceeds the number of RF chains, thereby alleviating the intrinsic dimensionality limitation of conventional hybrid beamforming. In addition, RSMA has also been investigated under practical hardware impairments and coarse quantization effects. Specifically,~\cite{quant_rsma} studied RSMA for quantized multi-user MIMO (MU-MIMO) systems with heterogeneous low-resolution digital-to-analog/analog-to-digital converter (DAC/ADC), showing that RSMA can effectively mitigate the inter-user interference while taking quantization distortion into account, particularly in medium-to-high signal-to-noise-ratio (SNR) regimes. Overall, these studies demonstrate that RSMA is an effective framework for overloaded multi-user systems by improving interference management, robustness, and user scalability beyond the RF chain limitation of conventional SDMA-based hybrid beamforming~\cite{rsmasdma, rsmasdma22}. Therefore, integrating RSMA into tri-hybrid beamforming is expected to further exploit the additional EM-domain DoF for scalable and energy-efficient multi-user transmission.

Nevertheless, the performance of existing architectures still heavily depends on the spatial channel conditions and fixed antenna structures at users. Motivated by this, fluid antenna system (FAS) has recently emerged as a promising technology for providing additional spatial diversity and channel reconfigurability through adaptive port selection~\cite{FAS}. In particular, FAS treats the antenna itself as a reconfigurable physical-layer resource, enabling adaptive channel shaping and flexible spatial-domain optimization through dynamic port selection~\cite{fluidjsac, fluidtut}. Consequently, extensive recent studies have demonstrated that FAS can significantly enhance communication performance in terms of SE~\cite{fasrate, fascap}, EE~\cite{fasfar, fasmfg}, outage probability~\cite{vcfas1, hbfa}, and system characterization~\cite{vcfas22, fasover} across various scenarios. Together with RSMA framework, these advances on FAS provide new opportunities for tri-hybrid beamforming systems, since the additional spatial flexibility and channel reconfigurability offered by FAS can further improve interference management, beamforming efficiency, and user adaptability in multi-user environments.

Motivated by the above observations, this paper proposes an FAS-enabled RSMA framework with tri-hybrid beamforming in overloaded multi-user downlink systems. The proposed framework aims to jointly exploit the reconfigurability of tri-hybrid beamforming at base-station (BS) and the user-side spatial reconfigurability of FAS, while RSMA is employed to effectively manage interference when the system is overloaded. In addition, by incorporating practical hardware power consumption and component-loss models, we develop an EE-oriented optimization framework for realistic tri-hybrid systems. The main contributions are summarized as follows:
\begin{itemize}
    \item We propose a unified FAS-enabled RSMA tri-hybrid beamforming architecture for overloaded multi-user downlink transmission. By combining DMA-induced EM-domain precoding with hybrid beamforming architecture at BS with FAS-based port selection at users, the proposed architecture provides additional spatial flexibility beyond conventional hybrid beamforming and fixed-position antenna (FPA)-based designs.
\item For the FAS-enabled transmission framework, we adopt a variable block-correlation-based FAS channel model to effectively characterize the spatial correlation among densely spaced fluid antenna ports. The resulting model provides a tractable yet accurate representation of the FAS channel, which is seamlessly incorporated into the proposed EE-oriented system design.
\item By explicitly modeling practical hardware power consumption and component losses, we first establish a realistic EE metric for the considered tri-hybrid beamforming system. Based on this model, we formulate an EE maximization problem for the proposed FAS-enabled RSMA tri-hybrid beamforming system. The formulated problem jointly considers RSMA common-rate allocation, FAS port selection, cascaded tri-hybrid precoding, Lorentzian-constrained DMA coefficients, transmit-power constraints, user quality-of-service (QoS) constraints, and practical hardware power consumption. Owing to the fractional EE objective, coupled RSMA rate expressions, and mixed continuous-discrete design variables, the resulting problem is highly non-convex.
\item To efficiently solve this challenging problem, we develop a Dinkelbach-based alternating optimization (AO) framework. The fractional EE objective is first transformed into a subtractive form using Dinkelbach's method. Then, within each AO iteration, the common-rate allocation is optimized via linear programming (LP), while the FAS port-selection is updated through a feasible candidate-port search. For the cascaded precoders, the hybrid digital/RF precoders are optimized by constructing a majorization-minimization (MM)-based surrogate and solving the RF-domain unit-modulus subproblem using Riemannian conjugate gradient (RCG) optimization. In addition, the EM precoder is updated through a projected MM-based procedure that preserves the block-diagonal DMA structure and Lorentzian constraint.
\item Simulation results demonstrate that the proposed framework consistently outperforms conventional benchmark architectures in terms of EE under various system configurations. In particular, the results verify that the joint exploitation of RSMA, DMA-based tri-hybrid beamforming, and FAS can effectively improve interference management, beamforming efficiency, and spatial adaptability in overloaded multi-user environments, while maintaining robust and scalable EE performance.
\end{itemize}

\begin{figure}[t]
	\begin{center}
		\includegraphics[width=0.8\columnwidth,keepaspectratio]%
		{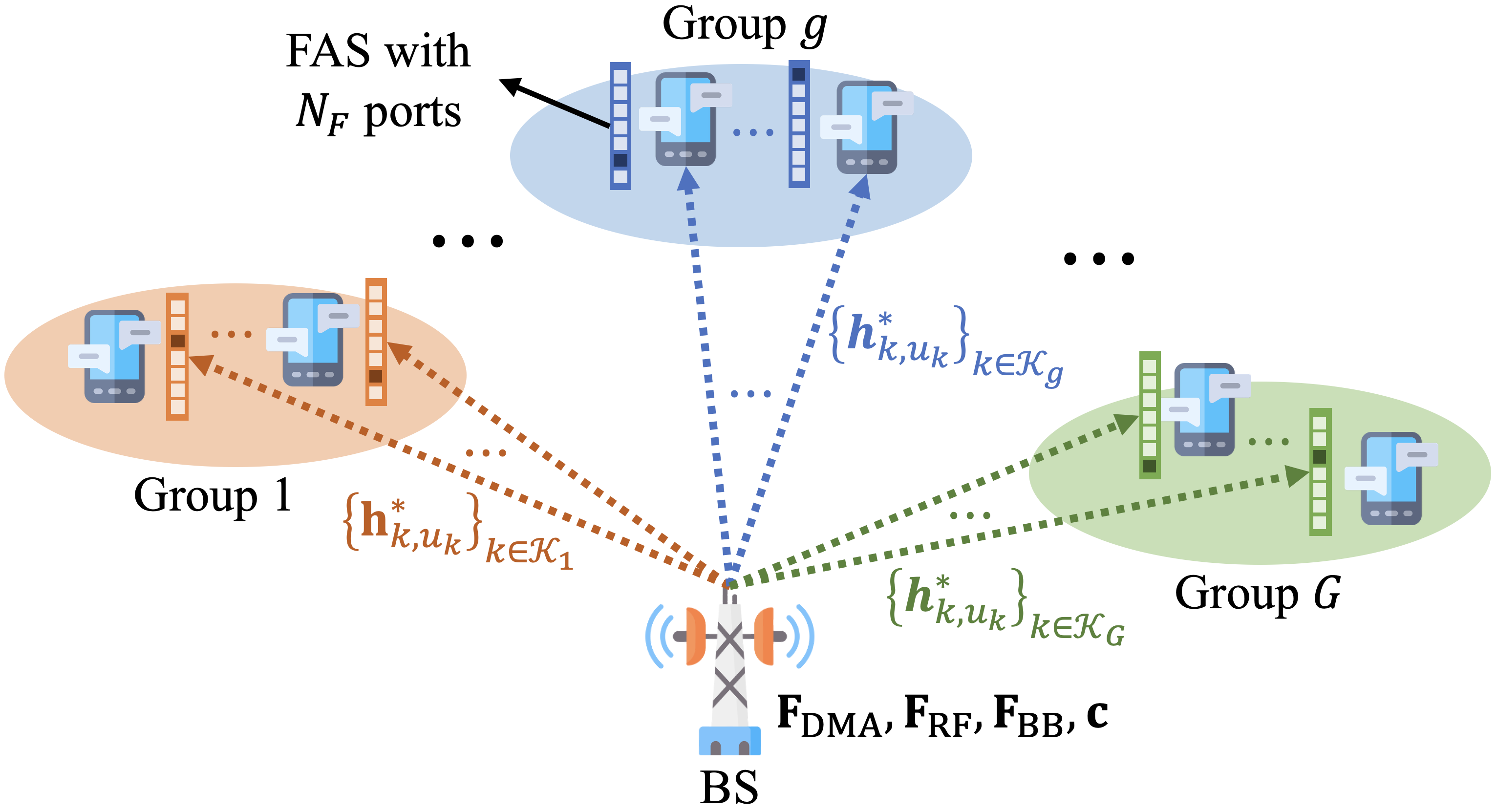}
		\caption{Illustration of FAS-enabled RSMA with tri-hybrid architecture.}
		\label{fig_sys}
	\end{center}
\end{figure}
\section{System Model}
\label{sec:system_model}
As illustrated in Fig.~\ref{fig_sys}, we consider a downlink multi-user system, where a BS is equipped with a DMA-based tri-hybrid beamforming architecture with $N_t$ antenna feeds. Each transmit antenna at BS feed excites $M$ DMA waveguides, and each waveguide consists of $N_{\rm uc}$ reconfigurable radiating unit cells~\cite{trimimo}, with total number of radiating elements $N_{\rm rad}=N_t M N_{\rm uc}$. The BS serves $K$ FAS-aided users indexed by $\mathcal K=\{1,\cdots,K\}$, where the set of candidate ports $\mathcal N_F\triangleq\{1,\cdots,N_F\}$ is linearly and equally placed in one dimension with aperture $W_F\lambda_F$, where $\lambda_F$ is the carrier wavelength.

The BS has $N_{\rm RF}$ RF chains, where $N_{\rm RF}\ll N_t$ and $N_{\rm RF}<K$~\cite{hchotcom}. Herein, we assume the sub-connected tri-hybrid architecture owing to its superior EE performance~\cite{trimimo, trimimo22, hbyx, heathjst}, where $N_t$ antenna feeds are partitioned into $N_{\rm RF}$ disjoint subarrays, each consisting of $N_{\rm sub}=\frac{N_t}{N_{\rm RF}}(\in\mathbb Z)$ antenna feeds. Furthermore, since by $N_{\rm RF}<K$, the digital precoder operates in an effectively overloaded regime, which makes conventional SDMA inadequate~\cite{alklf, hbyx}. To address this issue, we adopt the RSMA framework, which has demonstrated superior performance in overloaded systems compared to SDMA~\cite{rsmasdma, rsmasdma22, rsmanet}.

\subsection{GRS Transmission}
In particular, within RSMA, we employ a GRS framework~\cite{hchotcom, hchomrm}, which starts by partitioning users into $G\le N_{\rm RF}$ disjoint groups $\{\mathcal K_1,\cdots,\mathcal K_G\}$, where $\mathcal K_g\cap\mathcal K_{g'}=\emptyset$ for $g\neq g'$ and $\bigcup_{g=1}^{G}\mathcal K_g=\mathcal K$, with $\mathcal G\triangleq \{1, \cdots, G\}$. As a result, the BS is capable of serving a large number of users simultaneously though $G\le N_{\rm RF}$, in contrast to conventional hybrid beamforming that can support at most $N_{\rm RF}$ users~\cite{alklf, hbyx}. In addition, we assume that the users in the same group have similar dominant angular signatures, whereas the different-group signatures are sufficiently separated~\cite{MMM, hchotcom}.

Thereafter, for user $k\in\mathcal K_g$, its message $W_k$ is split into a group-common part and a private part as $    W_k=\{W_{c,k},W_{p,k}\}$, where $\{W_{c,k}\}_{k\in\mathcal K_g}$ are jointly encoded into the group-common stream $s_{c,g}$ and $W_{p,k}$ is encoded into the private stream $s_k$~\cite{hchotcom}. Therefore, the transmitted symbol vector is $    \mathbf s    \triangleq    [s_1 \cdots s_K~ s_{c,1} \cdots s_{c,G}]^{\mathrm T}\in\mathbb C^{N_s}$, with $    N_s=K+G$. The digital precoder is correspondingly written as $    \mathbf F_{\rm BB}    =    [ \mathbf f_1 \cdots \mathbf f_K ~\mathbf f_{c,1} \cdots \mathbf f_{c,G}]\in\mathbb C^{N_{\rm RF} \times N_s}$, where $\mathbf f_k$ and $\mathbf f_{c,g}$ denote the digital beamformers for the private stream of user $k$ and the group-common stream of group $g$, respectively.

\begin{figure}[t]
	\begin{center}
		\includegraphics[width=0.97\columnwidth,keepaspectratio]%
		{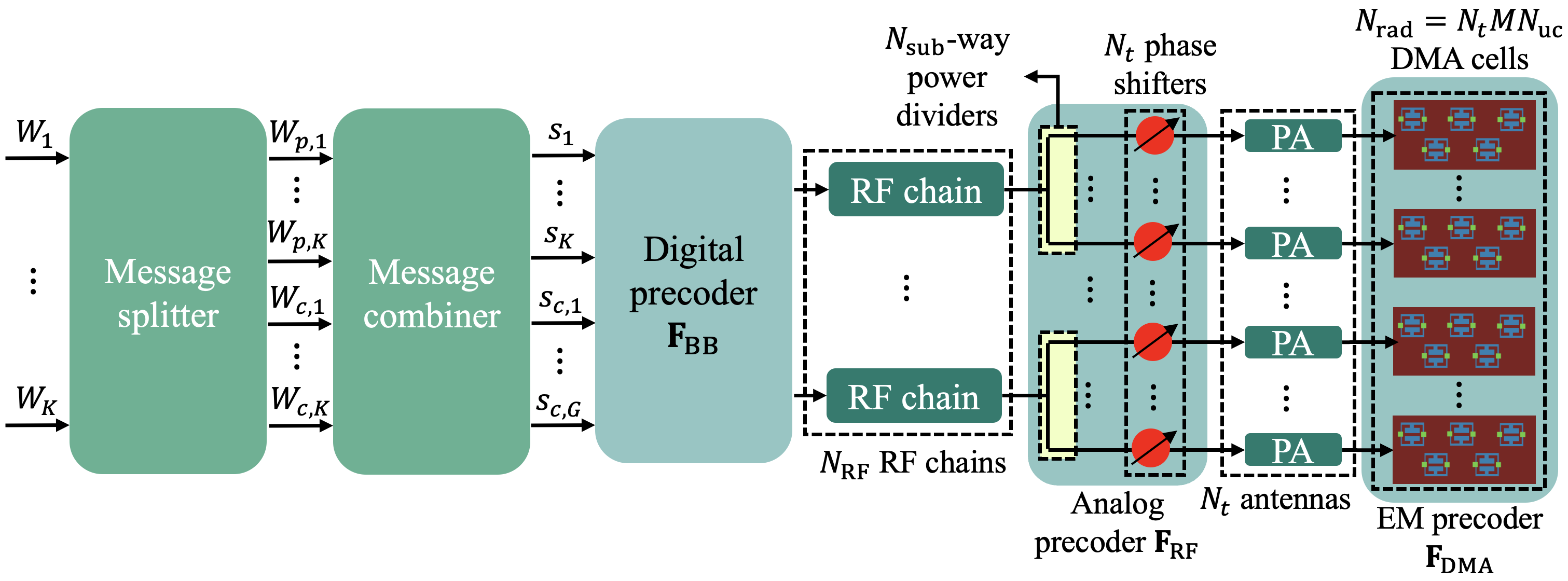}
		\caption{Illustration of the sub-connected tri-hybrid beamforming architecture under RSMA at BS.}
		\label{fig_tri}
	\end{center}
\end{figure}
\subsection{Tri-Hybrid Signal Model}
The considered sub-connected tri-hybrid architecture under GRS at BS is depicted in Fig.~\ref{fig_tri}, which performs transmit signal processing across three cascaded domains: digital baseband precoding, analog RF precoding, and DMA-based EM precoding~\cite{trimimo, trimimo22}. We assume that $\mathbf s\in\mathbb C^{N_s}$ satisfies $\mathbb E[\mathbf s\mathbf s^*]=\mathbf I_{N_s}$. The transmitted signal with tri-hybrid beamforming is then given by
\begin{equation}
    \mathbf x
    =
    \mathbf F_{\rm DMA}
    \mathbf F_{\rm RF}
    \mathbf F_{\rm BB}
    \mathbf s
    \in\mathbb C^{N_{\rm rad}},
    \label{eq:tri_hybrid_tx}
\end{equation}
with total transmit power constraint $    \mathbb E[\|\mathbf x\|_2^2]
    =
    \left\|
    \mathbf F_{\rm DMA}
    \mathbf F_{\rm RF}
    \mathbf F_{\rm BB}
    \right\|_F^2
    \le P_{\max}$. Herein, $\mathbf F_{\rm RF}
=
\mathrm{blkdiag}
\left(
\mathbf f_{{\rm RF},1},
\cdots,
\mathbf f_{{\rm RF},N_{\rm RF}}
\right)
\in\mathbb C^{N_t\times N_{\rm RF}}$ where $\mathbf f_{{\rm RF},r}
\in
\mathbb C^{N_{\rm sub}\times 1}$ is the analog RF precoder with block-diagonal structure induced by the sub-connected architecture~\cite{hbyx, heathjst}, implemented using phase shifters:
\begin{equation}
|[\mathbf f_{{\rm RF},r}]_n|=1~(\forall n=1,\cdots,N_{\rm sub}, \forall r=1,\cdots,N_{\rm RF}),
    \label{eq:rf_constraint}
\end{equation}
where $[\cdot]_n$ is the $n$th element of the vector. Accordingly, the feasible set of $\mathbf F_{\rm RF}$ is defined as
\begin{equation}
\label{frfset}
\begin{aligned}
\mathcal F_{\rm RF}\triangleq\{&\mathbf F_{\rm RF}:\mathbf F_{\rm RF}=\mathrm{blkdiag}
\left(
\mathbf f_{{\rm RF},1},
\cdots,
\mathbf f_{{\rm RF},N_{\rm RF}}
\right),\eqref{eq:rf_constraint}\}.
\end{aligned}
\end{equation}
In addition, $\mathbf F_{\rm DMA}\in\mathbb C^{N_{\rm rad}\times N_t}$ is the DMA-induced EM precoder. The DMA-layer maps the $N_t$ antenna-feed signals to $N_{\rm rad}$ radiating unit cells. Since each feed excites its own DMA subarray, $\mathbf F_{\rm DMA}$ also follows the block-diagonal structure~\cite{trimimo}: $\mathbf F_{\rm DMA}
    =
    \mathrm{blkdiag}
    \left(
    \mathbf f_{{\rm DMA},1},
    \cdots,
    \mathbf f_{{\rm DMA},N_t}
    \right)\in\mathbb C^{N_{\rm rad}\times N_t}$, where $   \mathbf f_{{\rm DMA},n}
    =
    \left[
    f_{1,n} \cdots f_{M N_{\rm uc},n}
    \right]^{\mathrm T}
    \in\mathbb C^{M N_{\rm uc}}$ denotes the DMA subarray response associated with the $n$th antenna feed.

For the $\ell$th unit cell of the $n$th DMA subarray, the EM-domain coefficient is modeled as $   f_{\ell,n}
    =
    \eta_{\ell,n}\alpha_{\ell,n}$, where the fixed $\eta_{\ell,n}$ with $|\eta_{\ell,n}|\le 1$ captures the waveguide propagation effect, including phase advance and attenuation, and the reconfigurable beamforming weight $\alpha_{\ell,n}$ follows the Lorentzian constraint~\cite{dma1, dma33}: $    \alpha_{\ell,n}
    =
    \frac{-j+e^{j\phi_{\ell,n}}}{2}~(    \phi_{\ell,n}\in[0,2\pi))$. Accordingly, the feasible set of $\mathbf F_{\rm DMA}$ is defined as
\begin{equation}
\begin{aligned}
    \mathcal F_{\rm DMA}\triangleq   \Big\{   & \mathbf F_{\rm DMA} : 
    \mathbf F_{\rm DMA}
    =
    \mathrm{blkdiag}
    \left(
    \mathbf f_{{\rm DMA},1},
    \cdots,
    \mathbf f_{{\rm DMA},N_t}
    \right),\\
   & f_{\ell, n}=\eta_{\ell,n}
    \frac{-j+e^{j\phi_{\ell,n}}}{2}, \phi_{\ell,n}\in[0,2\pi)
    \Big\}.
    \end{aligned}
    \label{eq:dma_feasible_set}
\end{equation}

\subsection{FAS Channel Model with Variable Block Correlation}
\label{subsec:fas_variable_bc_model}
For user $k$, the channel from BS to $n$th FAS port is denoted by $\mathbf h_{k,n}^*\in\mathbb C^{1\times N_{\rm rad}}$. By stacking them, we define $    \mathbf H_k
    \triangleq
    \begin{bmatrix}
    \mathbf h_{k,1}^{*}\\
    \vdots\\
    \mathbf h_{k,N_F}^{*}
    \end{bmatrix}
    \in\mathbb C^{N_F\times N_{\rm rad}}$. Herein, ${\mathbf h}_{k,n}$ follows
    ~\cite{heathjst, fastame}:
\begin{equation}
\label{svm}
{\mathbf h}_{k,n}
=
\sqrt{\frac{N_{\rm rad}}{L_k}}
\sum_{t=0}^{L_k-1}
{\beta}_{k,t}
e^{-j k_0 r_{n}\cos \phi_{k,t}}
\mathbf a_{\rm DMA}
(\theta_{k,t},\varphi_{k,t}),
\end{equation}
where $r_{n}\triangleq\frac{(n-1)W_F\lambda_F}{N_F-1}$ is the position of the $n$th FAS port, and $L_k$ denotes the number of paths for user $k$. In addition, ${\beta}_{k,t}\sim\mathcal {CN}(0, 1)$, $\theta_{k,t}$, $\varphi_{k,t}$, and $\phi_{k,t}$ denote the complex path gain, elevation and azimuth angle-of-departure (AoD), and angle-of-arrival (AoA) from the transmitter to user $k$ of the $t$th path associated with the $n$th FAS port, respectively, and $\mathbf a_{\rm DMA}$ is the normalized array response vector. We assume the DMA as a uniform planar array (UPA) architecture in the $xy$ plane, with $N_{\rm uc}$ elements in the $x$ direction and $MN_t$ waveguides in the $y$ direction, with inter-element spacings $d_x$ and $d_y$, respectively~\cite{trimimo}. Let $k_0=\frac{2\pi}{\lambda_F}$ denote the free-space wavenumber. Then, the normalized DMA array response vector can be expressed as~\cite{trimimo, hbyx, heathjst}: $\mathbf a_{\rm DMA}
(\theta,\varphi)=\frac{1}{\sqrt{N_{\rm rad}}}
\mathbf a_y(\theta,\varphi)
\otimes
\mathbf a_x
(\theta,\varphi)$, where $\mathbf a_x
(\theta,\varphi)
=\left[\{e^{j(m)k_0d_x\sin\theta\cos\varphi}\}_{m=0}^{N_{\rm uc}-1}\right]^{\mathrm T}
\in
\mathbb C^{N_{\rm uc}\times 1}$ and $\mathbf a_y
(\theta,\varphi)
=
\left[\{e^{j(n)k_0d_y\sin\theta\sin\varphi}\}_{n=0}^{MN_t-1}\right]^{\mathrm T}
\in
\mathbb C^{MN_t\times 1}$. For $h_{k,n,m}\triangleq[\mathbf h_{k,n}]_m$, the spatial correlation between $m$ and $m'$th DMAs and the $n$ and $n'$th FAS ports is modeled as~\cite{fastame, pal2026xlDMA}:\footnote{Following the independent and identically distributed (i.i.d.) channel assumption adopted for DMA-based uplink reception in~\cite{pal2026xlDMA}, we invoke propagation-channel reciprocity and adopt the corresponding uncorrelated fading assumption across the DMA radiating elements for our downlink transmission. Meanwhile, the user-side FAS port correlation is explicitly retained through $\hat{\mathbf\Sigma}_k$.} 
$\mathbb E
\left[
h_{k,n,m}
h_{k,n',m'}^{*}
\right]=[\mathbf \Sigma_k]_{n,n'}\delta_{m,m'}$, where $\delta_{m,m'}$ is the Kronecker delta, and $\mathbf \Sigma_k\in\mathbb C^{N_F\times N_F}$ denotes the FAS correlation matrix of user $k$~\cite{FAS, fastame}: $[\mathbf \Sigma_k]_{i,j}
=
J_0\left(
\frac{2\pi|i-j|W_F}{N_F-1}
\right)\triangleq \sigma_{k,i,j}$, where $J_0(\cdot)$ is the zeroth-order Bessel function of the first kind. Hence, the exact $\boldsymbol\Sigma_k$ is given by $\mathbf \Sigma_k={\rm toeplitz}\left(\sigma_{k,1,1}, \cdots, \sigma_{k,1,N_F}\right)$.

To obtain a tractable yet accurate representation of $\mathbf \Sigma_k$, we adopt the variable block-correlation model~\cite{vcfas1, vcfas22}. Specifically, $\mathbf \Sigma_k$ is approximated by a block-diagonal matrix:
\begin{equation}
\hat{\mathbf \Sigma}_k
\triangleq
{\rm blkdiag}
\left(
\mathbf A_{k,1},
\cdots,
\mathbf A_{k,D_k}
\right)\in\mathbb R^{N_F \times N_F},
\label{eq:variable_bc_matrix}
\end{equation}
where $D_k$ is the number of spatial correlation blocks with $D_k=2W_F$ by approximation in~\cite{newcor}, and
\begin{equation}
\mathbf A_{k,d}
=
\begin{bmatrix}
1 & \rho_{k,d} & \cdots & \rho_{k,d}\\
\rho_{k,d} & 1 & \cdots & \rho_{k,d}\\
\vdots & \vdots & \ddots & \vdots\\
\rho_{k,d} & \rho_{k,d} & \cdots & 1
\end{bmatrix}
\in\mathbb R^{L_{k,d}\times L_{k,d}},
\label{eq:block_corr_submatrix}
\end{equation}
with $\rho_{k,d}\in[0,1]$ and $\sum_{d=1}^{D_k}L_{k,d}=N_F$. Let ${\rm Eig} (\cdot)$ denote the row vector containing all eigenvalues of the matrix in non-increasing order. Unlike the conventional constant block-correlation model~\cite{newcor}, herein, $\{\rho_{k,d}\}$ is allowed to vary across different $d$, thereby providing a more accurate approximation of the original $\mathbf \Sigma_k$~\cite{vcfas1, vcfas22}. Thereby, ${\rm Eig}(\mathbf A_{k,d})$ is given by~\cite{vcfas1, vcfas22}:
\begin{equation}
{\rm Eig}(\mathbf A_{k,d})
=
\left[
1+\rho_{k,d}(L_{k,d}-1),
\underbrace{
1-\rho_{k,d},
\cdots,
1-\rho_{k,d}
}_{L_{k,d}-1~{\rm elements}}
\right].
\label{eq:block_eigenvalues}
\end{equation}
Therefore, for given $\{L_{k,d}\}_{d=1}^{D_k}$, $\{\rho_{k,d}\}_{d=1}^{D_k}$ is determined by minimizing the eigenvalue-domain approximation error:
\begin{equation}
\min_{\{\rho_{k,d}\}_{d=1}^{D_k}}
\left\|
{\rm Eig}(\mathbf \Sigma_k)
-
{\rm Eig}(\hat{\mathbf \Sigma}_k)
\right\|_2^2~{\rm s.t.}~
\forall \rho_{k,d}\in[0,1],
\label{eq:variable_bc_design}
\end{equation}
which yields the solution for $L_{k,d}\ge 2$\footnote{For $L_{k,d}=1$, $\mathbf{A}_{k,d}=[1]~(\forall \rho_{k,d}\in[0,1])$. Thus, the objective in (9) is independent of $\rho_{k,d}$, and we may set $\tilde{\rho}_{k,d}=0$ without loss of generality.}
\begin{equation}
\tilde{\rho}_{k,d}
=
\min
\left\{
\max
\left\{
\frac{
(L_{k,d}-1)\lambda_{k,d}
-
\sum_{q=1}^{L_{k,d}-1}\lambda_{k,d,q}
}{
L_{k,d}(L_{k,d}-1)
},
0
\right\},
1
\right\},
\label{eq:rho_opt_variable_bc}
\end{equation}
where $\lambda_{k,d}$ denotes the dominant eigenvalue of $\mathbf \Sigma_k$ assigned to $d$th block, i.e., ${\rm Eig}(\boldsymbol\Sigma_k )= [\boldsymbol\Lambda _{1,k} ~\boldsymbol\Lambda _{2,k} ]$ with $\boldsymbol\Lambda_{1,k}=[\lambda_{k,1} \cdots \lambda_{k,D_k}]$ and $\boldsymbol\Lambda_{2,k}=[\lambda_{k,D_k+1}\cdots \lambda_{k,N_F}]$, and $\mathcal K_{d,k}\triangleq\{\lambda_{k,d,q}\}_{q=1}^{L_{k,d}-1}$ denote the remaining eigenvalues assigned to that block from $\boldsymbol\Lambda_{2,k}$, which can be obtained by~\cite[Algorithm~1]{vcfas1} with iteratively utilizing~\eqref{eq:rho_opt_variable_bc}. Accordingly, the block sizes are determined as $L_{k,d}=|\mathcal K_{d,k}|+1~(d=1,\cdots,D_k)$, and the corresponding $\{\tilde\rho_{k,d}\}_{d=1}^{D_k}$ are obtained.

Using the resulting $\hat{\mathbf \Sigma}_k$,~$\mathbf H_k$ can be equivalently represented through $\mathbf H_k
=
\hat{\mathbf \Sigma}_k^{1/2}
\tilde{\mathbf H}_k$~\cite{fastame}, where $\tilde{\mathbf H}_k\in\mathbb C^{N_F \times N_{\rm rad}}$ denotes an auxiliary channel whose entries are i.i.d. by $\mathcal{CN}(0,1)$. 

\subsection{Achievable Rate}
\label{sec:rate}
Let $u_k\in\mathcal N_F$ denote the selected FAS port of user $k$. The effective channel after DMA is then $    \bar{\mathbf h}_{k,u_k}^{*}
    \triangleq
    \mathbf h_{k,u_k}^{*}
    \mathbf F_{\rm DMA}
    \in\mathbb C^{1\times N_t}$, and the received signal at user $k$ is therefore
\begin{equation}
    y_k
    =
    \mathbf h_{k, u_k}^*
    \mathbf F_{\rm DMA}
    \mathbf F_{\rm RF}
    \mathbf F_{\rm BB}
    \mathbf s
    +    n_k     =
    \bar{\mathbf h}_{k,u_k}^*
    \mathbf F
    \mathbf s
    +
    n_k,
    \label{eq:received_signal}
\end{equation}
where $n_k\sim\mathcal{CN}(0,\sigma_k^2)$, $\mathbf F\triangleq \mathbf F_{\rm RF} \mathbf F_{\rm BB}\in\mathbb C^{N_t\times N_s}$ is the hybrid precoder expressed by $\mathbf F=[\mathbf w_1\cdots \mathbf w_K~\mathbf w_{c,1}\cdots \mathbf w_{c,G}]$. For user $k\in\mathcal K_g$, $y_k$ can be decomposed as
\begin{equation}
\begin{aligned}
    y_k
    =&
    \underbrace{
    \bar{\mathbf h}_{k,u_k}^*\mathbf w_{c,g}s_{c,g}
    }_{\substack{\text{desired}\\ \text{group-common stream}}}
    +
    \underbrace{
    \bar{\mathbf h}_{k,u_k}^*\mathbf w_k s_k
    }_{\text{desired private stream}}
    \\
    &+
    \underbrace{
    \sum_{i\neq k}
    \bar{\mathbf h}_{k,u_k}^*\mathbf w_i s_i
    }_{\substack{\text{interference from}\\\text{other private streams}}}
    +
    \underbrace{
    \sum_{j\neq g}
    \bar{\mathbf h}_{k,u_k}^*\mathbf w_{c,j}s_{c,j}
    }_{\substack{\text{inter-group}\\ \text{common-stream interference}}}
    +    \underbrace{
    n_k
    }_{\text{AWGN}}.
    \label{eq:received_decomposition}
\end{aligned}
\end{equation}
\subsubsection{Common-Stream Decoding}
From~\eqref{eq:received_decomposition}, the signal-to-noise-ratio (SINR) for decoding $s_{c,g}$ is given by
\begin{equation}
    \gamma_{c,k}
    =
    \frac{
    |\bar{\mathbf h}_{k,u_k}^*\mathbf w_{c,g}|^2
    }{
    \sum_{i=1}^{K}
    |\bar{\mathbf h}_{k,u_k}^*\mathbf w_i|^2
    +
    \sum_{j\neq g}
    |\bar{\mathbf h}_{k,u_k}^*\mathbf w_{c,j}|^2
    +
    \sigma_k^2
    }.
    \label{eq:common_sinr}
\end{equation}
The corresponding common-stream decoding rate is $ R_{c,k}
    =
    \log_2(1+\gamma_{c,k})$, and since $s_{c,g}$ should be decoded by all users in group $g$, the achievable group-common rate is $    R_{c,g}(\mathbf F, \mathbf u)
    =
    \min_{k\in\mathcal K_g}
    R_{c,k}$, where $\mathbf u\triangleq [u_1 \cdots u_K]^{\mathrm T}$. Then, $s_{c,g}$ is decoded for user $k\in\mathcal K_g$. Next, $s_{c,g}$ conveys $\{W_{c,k}\}_{k\in\mathcal K_g}$ for all users $k\in\mathcal K_g$. Let $C_k$ denote the fraction of the group-common rate allocated to user $k$. Then, $    \sum_{k\in\mathcal K_g} C_k
    \le
    R_{c,g}~ (\forall g)$.

\subsubsection{Private-Stream Decoding}
After decoding and removing $s_{c,g}$ via successive interference cancellation (SIC), user $k$ decodes $s_k$. The corresponding private-stream SINR is
\begin{equation}
    \gamma_{p,k}
    =
    \frac{
    |\bar{\mathbf h}_{k,u_k}^*\mathbf w_k|^2
    }{
    \sum_{i\neq k}
    |\bar{\mathbf h}_{k,u_k}^*\mathbf w_i|^2
    +
    \sum_{j\neq g}
    |\bar{\mathbf h}_{k,u_k}^*\mathbf w_{c,j}|^2
    +
    \sigma_k^2
    }.
    \label{eq:private_sinr}
\end{equation}
The private rate and total rate of user $k$ are respectively given by $    R_{p,k}
    =
    \log_2(1+\gamma_{p,k})$, and the overall data rate of user $k$ can then be expressed as $    R_k
    =
    R_{p,k}+C_k$.
    
\subsection{Power Consumption Model of the Sub-Connected Tri-Hybrid Beamforming Architecture}
The total power consumption of the sub-connected tri-hybrid beamforming architecture is governed by the RF components involved in each signal processing stage. Specifically, we denote $P_{\rm PA}$ as the power consumption of power amplifier: $P_{\mathrm{PA}}=\frac{ \left\|
    \mathbf F_{\rm DMA}
    \mathbf F_{\rm RF}
    \mathbf F_{\rm BB}
    \right\|_F^2}{\eta_{\mathrm{PA}}}$, where $\eta_{\rm PA}$ is the power amplifier efficiency, $P_{\rm DAC}$ for a digital-to-analog converter (DAC), $P_{\rm LO}$ for a local oscillator, $P_{\rm RF}$ for the combined RF front-end components including the mixer, low-pass filter, and hybrid with buffer, and $P_{\rm PS}$ for a phase shifter. In addition, we account for the component loss $L_c$ by introducing $L_{\rm PS}$ for the loss associated with phase shifters and $L_{\rm D}(N_a)\triangleq \bar{L}_{\rm D}\lceil \log_2 N_a \rceil~[{\rm in~dB}]$ for the loss of an $N_a$-way power divider, where $\bar{L}_{\rm D}$ represents the static loss of a two-way divider~\cite{madc, trimimo}. Following the modeling approach in~\cite{madc}, the overall power consumption and component losses for each architecture are summarized in Table~\ref{tab:power_model}. It is worth noting that the power consumption of the varactor diodes used in DMAs is assumed to be negligible~\cite{dma1}. Consequently, the dominant factors influencing the total power consumption are the number of RF chains and the number of phase shifters.

\begin{table}[t]
\centering
\caption{Power Consumption and Component Loss}
\label{tab:power_model}
\renewcommand{\arraystretch}{1.2}
\begin{tabular}{lcc}
\toprule
\textbf{Component} & \textbf{Notation} & \textbf{Value} \\
\midrule
Power amplifier efficiency & $\eta_{\mathrm{PA}}$ & $27$~\% \\
Power amplifier & $P_{\mathrm{PA}}$ & $\frac{ \left\|
    \mathbf F_{\rm DMA}
    \mathbf F_{\rm RF}
    \mathbf F_{\rm BB}
    \right\|_F^2}{\eta_{\mathrm{PA}}}$ \\
Phase shifter (active / passive) & $P_{\mathrm{PS}}$ & $21.6 / 0$~mW \\
DAC & $P_{\mathrm{DAC}}$ & $75.8$~mW \\
Local oscillator & $P_{\mathrm{LO}}$ & $22.5$~mW \\
RF chain & $P_{\mathrm{RF}}$ & $31.6$~mW \\
Varactor diode & $P_{\mathrm{VAR}}$ & $0$~mW \\
\hline
Phase shifter (active / passive) & $L_{\mathrm{PS}}$ & $-2.3 / 8.8$~dB \\
Two-way power divider & $\bar{L}_{\mathrm{D}}$ & $0.6$~dB \\
\bottomrule
\end{tabular}
\end{table}

Assuming $N_{\rm sub}$-way power divider, the component loss for the tri-hybrid architecture is given as $L_c=L_{\rm D} (N_{\rm sub}) L_{\rm PS}$, and the power consumption is
\begin{equation}
\label{powertri}
P_c=P_{\rm LO}+P_{\rm PA}+N_{\rm RF}(2P_{\rm DAC}(b_{\rm DAC}, F_s)+P_{\rm RF})+N_t P_{\rm PS},
\end{equation}
where the formula of $P_{\rm DAC}(b_{\rm DAC},F_s)$ is given in~\cite[Equation~(13)]{madc} with $F_s$ Hz DAC sampling and $b_{\rm DAC}$ bits of resolution. With $N_{\rm rad}=N_t M N_{\rm uc}$ radiating elements, the tri-hybrid architecture significantly increases the number of radiating elements under the same power budget compared to conventional sub-connected hybrid beamforming with $N_t$ elements~\cite{trimimo}, achieving improved power-efficiency.

To enable a fair comparison across different architectures with heterogeneous $L_c$, we consider the input power $P_{\rm in}$:
\begin{equation}
\label{pmpi}
P_{\rm in}
=
L_c
\mathbb E[\|\mathbf x\|_2^2]
=
L_c
\left\|
\mathbf F_{\rm DMA}
\mathbf F_{\rm RF}
\mathbf F_{\rm BB}
\right\|_F^2
\le
L_cP_{\max}.
\end{equation}
Accordingly, instead of imposing the same $P_{\max}$, we adopt a unified input-power budget $P_{\max}'\triangleq L_cP_{\max}$ for all compared architectures, which leads to different $P_{\max}$ by different $L_c$, thereby enabling a fair comparison under different hardware-loss characteristics. This setting will be reflected in Section~\ref{simres}.

\subsection{Problem Formulation}
\label{subsec:fas_problem_formulation}
The EE is defined as the ratio of the sum-rate and $P_c$: $\mathrm{EE}\triangleq \frac{\sum_{k=1}^K (R_{p,k}+C_k)}{P_c}$. Accordingly, the main EE maximization problem is formulated as
\begin{equation}
\label{prob:fas_tri_hybrid_grs}
\begin{aligned}
&
\max_{\substack{
\mathbf F_{\rm BB},
\mathbf F_{\rm RF},\\
\mathbf F_{\rm DMA},
\mathbf c,
\mathbf u
}}
~
\frac{
\sum_{k=1}^{K}
\left(
R_{p,k}+C_k
\right)
}{
\frac{
\left\|
\mathbf F_{\rm DMA}
\mathbf F_{\rm RF}
\mathbf F_{\rm BB}
\right\|_F^2
}{\eta_{\rm PA}}
+
P_{\rm ex}
}
\\
\mathrm{s.t.}~
&
\mathbf F_{\rm RF}\in\mathcal F_{\rm RF}, \mathbf F_{\rm DMA}\in\mathcal F_{\rm DMA},
\left\|
\mathbf F_{\rm DMA}
\mathbf F_{\rm RF}
\mathbf F_{\rm BB}
\right\|_F^2
\le
P_{\max},
\\
&
R_{p,k}+C_k
\ge
R_{{\rm th},k}~(\forall k\in\mathcal K), \mathbf c\ge\mathbf 0,
\\
&
\sum_{k\in\mathcal K_g}C_k\le R_{c,g}~(\forall g\in\mathcal G), u_k\in\mathcal N_F~(\forall k\in\mathcal K).
\end{aligned}
\end{equation}
where $P_{\rm ex}\triangleq P_c - P_{\rm PA}$, which is a constant. Problem~\eqref{prob:fas_tri_hybrid_grs} is highly non-convex due to the fractional objective, the cascaded tri-hybrid precoders, the unit-modulus RF constraint, the Lorentzian DMA constraint, the discrete FAS port-selection variables, and the coupled RSMA SINR expressions. 

\section{Proposed Dinkelbach-AO Framework}
\label{sec:algorithm}
To tackle~\eqref{prob:fas_tri_hybrid_grs}, we develop an Dinkelbach-based AO framework. Since the objective in~\eqref{prob:fas_tri_hybrid_grs} is fractional, we first employ Dinkelbach's transform~\cite{Din}. We then decompose the original highly-coupled design into AO framework: i) common-rate allocation, ii) FAS-port allocation iii) hybrid precoder design, and iv) EM precoder design. For a given Dinkelbach parameter $\lambda$,~\eqref{prob:fas_tri_hybrid_grs} is converted into the following subtractive-form:
\begin{equation}
\label{prob:dinkelbach}
\begin{aligned}
&\max_{\substack{\mathbf F_{\rm BB},\mathbf F_{\rm RF},\\ \mathbf F_{\rm DMA},\mathbf c, \mathbf u}}\sum_{k=1}^{K} (R_{p,k}+C_k)-\lambda
\left(
\frac{\|\mathbf F_{\rm DMA}\mathbf F_{\rm RF}\mathbf F_{\rm BB}\|_F^2
}{\eta_{\rm PA}}+P_{\rm ex}\right)
\\
&\mathrm{s.t.}~\mathbf F_{\rm RF}\in\mathcal F_{\rm RF},~\mathbf F_{\rm DMA}\in\mathcal F_{\rm DMA},~\|\mathbf F_{\rm DMA}\mathbf F_{\rm RF}\mathbf F_{\rm BB}\|_F^2
\le P_{\max},
\\
&~~~~~R_{p,k}+C_k\ge R_{{\rm th},k}~(\forall k\in\mathcal K), ~\mathbf c\ge \mathbf 0,
\\
&~~~~~\sum_{k\in\mathcal K_g} C_k\le R_{c,g}~(\forall g\in\mathcal G), ~u_k \in\mathcal N_F~(\forall k\in\mathcal K).
\end{aligned}
\end{equation}
After solving~\eqref{prob:dinkelbach} by upcoming AO framework, $\lambda$ is updated:
\begin{equation}
\label{eq:dinkelbach_update}
\lambda
\leftarrow
\frac{
\sum_{k=1}^{K}(R_{p,k}+C_k)
}{
\frac{
\|\mathbf F_{\rm DMA}\mathbf F_{\rm RF}\mathbf F_{\rm BB}\|_F^2
}{\eta_{\rm PA}}
+P_{\rm ex}
}.
\end{equation}

\subsection{Update of $\mathbf c$}\label{upc}
For fixed feasible $\mathbf F_{\rm BB}$, $\mathbf F_{\rm RF}$, $\mathbf F_{\rm DMA}$ and $\mathbf u$, 
the corresponding subproblem becomes the following LP:
\begin{equation}
\label{prob:c_update}
\begin{aligned}
&\max_{\mathbf c}~\sum_{k=1}^{K} C_k
\\
\mathrm{s.t.}&~
C_k\ge \left[R_{{\rm th},k}-R_{p,k}\right]^+ (\forall k\in\mathcal K), \sum_{k\in\mathcal K_g}C_k\le R_{c,g}~(\forall g\in\mathcal G),
\end{aligned}
\end{equation}
where $[x]^+\triangleq \max(x, 0)$, which can be solved by CVX~\cite{boyd}.\footnote{Provided that feasibility is maintained after the initialization described later, the fixed precoders and FAS ports, together with the previous rate allocation $\mathbf c^{\rm old}$, satisfy the original constraints. Thus, the feasibility of~\eqref{prob:c_update} is guaranteed since $\mathbf c=\mathbf c^{\rm old}$ satisfies all its constraints.
}

\subsection{Update of $\mathbf u$}\label{upu}
\label{subsec:update_u}
For fixed $\mathbf F_{\rm RF}$, $\mathbf F_{\rm BB}$, $\mathbf F_{\rm DMA}$, and $\mathbf c$, the corresponding $\mathbf u$-subproblem is given by:
\begin{equation}
\label{prob:u_update}
\begin{aligned}
&\max_{\mathbf u}~
\sum_{k=1}^{K} R_{p,k}
\\
\mathrm{s.t.}~
&
R_{p,k}+C_k
\ge
R_{{\rm th},k}, u_k\in\mathcal N_F~(\forall k\in\mathcal K),
\\
&
\sum_{i\in\mathcal K_g} C_i
\le
R_{c,k}~(\forall k\in\mathcal K_g, \forall g\in\mathcal G),
\end{aligned}
\end{equation}
Since $R_{p,k}$ and $R_{c,k}$ can be evaluated using the expressions in Section~\ref{sec:rate},~\eqref{prob:u_update} is separable across $\mathcal K$. Therefore, for each user $k\in\mathcal K_g$, we define the feasible set of ports as $\mathcal U_k
\triangleq
\left\{
u_k\in\mathcal N_F:
R_{p,k}+C_k\ge R_{{\rm th},k},
R_{c,k}
\ge
\sum_{i\in\mathcal K_g}C_i
\right\}$.\footnote{Herein, $\mathcal U_k\neq \emptyset$ since we have already solved~\eqref{prob:c_update}, which guarantees at least one $u_k$ that satisfies the constraint.} The optimal port for user $k$ is then obtained by~\cite{FAS, fluidjsac, fluidtut}:
\begin{equation}
\label{eq:fas_port_update}
u_k^{\bullet}
=
\argmax_{u_k\in\mathcal U_k}
R_{p,k}.\footnote{Since $P_c$ is constant for fixed precoders, maximizing $R_{p,k}$ is equivalent to maximizing EE.}
\end{equation}
Accordingly, the updated $\mathbf u$ is $\mathbf u^{\bullet}
=
[u_1^{\bullet}\cdots u_K^{\bullet}]^{\mathrm T}$.

\subsection{Update of $\mathbf F_{\rm BB}$ and $\mathbf F_{\rm RF}$}
\label{subsec:update_hybrid_precoder}
For fixed $\mathbf F_{\rm DMA}$, $\mathbf c$, and $\mathbf u$, the corresponding optimization block of~\eqref{prob:dinkelbach} becomes
\begin{equation}
\label{prob:F_block_original}
\begin{aligned}
&\max_{\mathbf F_{\rm RF},\mathbf F_{\rm BB}}R-\frac{\lambda }{\eta_{\rm PA}}
\|\mathbf F_{\rm DMA}\mathbf F\|_F^2
\\
\mathrm{s.t.}&~
\mathbf F=\mathbf F_{\rm RF}\mathbf F_{\rm BB},
~\mathbf F_{\rm RF}\in\mathcal F_{\rm RF}, \sum_{k\in\mathcal K_g} C_k
\le
R_{c,g}~(\forall g\in \mathcal G),
\\
&\|\mathbf F_{\rm DMA}\mathbf F\|_F^2\le P_{\max},~R_{p,k}+C_k\ge R_{{\rm th},k}~(\forall k\in\mathcal K),
\end{aligned}
\end{equation}
where $R\triangleq
\underbrace{\sum_{k=1}^{K}R_{p,k}}_{\triangleq R_p}
+
\sum_{k=1}^{K}C_k$. Herein, since $\mathbf c$ is fixed in this block, $\sum_{k=1}^K C_k$ is constant with respect to $\mathbf F$. We first approximate $R_{c,g}
=
\min_{k\in\mathcal K_g}R_{c,k}$ by the LogSumExp function to tackle its non-smoothness~\cite{jparkrsma, rsmawcl}: $\tilde R_{c,g}
=
-\frac{1}{\alpha}
\log
\left(
\sum_{k\in\mathcal K_g}
\exp\left(-\alpha R_{c,k}\right)
\right)$, where $\alpha>0$ is the smoothing parameter and $\alpha \rightarrow \infty$ leads to better approximation. Next, we construct a proximal MM lower-bound~\cite{mmtsp} for the objective and to handle the rate-dependent constraints in~\eqref{prob:F_block_original} in a tractable and differentiable manner, we introduce smooth penalty terms. Similar to $\tilde R_{c,g}$, we first replace $[x]^+$ with following LogSumExp approximation~\cite{jparkrsma}: $[x]^+_{\epsilon}
\triangleq
\frac{1}{\epsilon}
\log\left(1+\exp(\epsilon x)\right)$, where $\epsilon>0$ controls the accuracy and as $\epsilon\rightarrow\infty$, $[x]^+_{\epsilon}$ converges to $[x]^+$. By $[x]^+_{\epsilon}$, we can define the smooth violation functions, which correspond to each rate-dependent constraints in~\eqref{prob:F_block_original}, as $\tilde v_{p,k}
\triangleq
\left[
R_{{\rm th},k}
-
C_k
-
R_{p,k}
\right]^+_{\epsilon}$ and $\tilde v_{c,g}\triangleq
\left[
\sum_{k\in\mathcal K_g}C_k
-
\tilde R_{c,g}
\right]^+_{\epsilon}$. Then,~\eqref{prob:F_block_original} is approximated by the following smooth penalized problem:
\begin{equation}
\label{prob:F_block_smooth_penalized}
\begin{aligned}
&\max_{\mathbf F_{\rm RF},\mathbf F_{\rm BB}} 
\Psi_{\epsilon}
-
\frac{\lambda }{\eta_{\rm PA}}
\|\mathbf F_{\rm DMA}\mathbf F\|_F^2
\\
&\mathrm{s.t.}~
\mathbf F=\mathbf F_{\rm RF}\mathbf F_{\rm BB}, \mathbf F_{\rm RF}\in\mathcal F_{\rm RF}, \|\mathbf F_{\rm DMA}\mathbf F\|_F^2\le P_{\max},
\end{aligned}
\end{equation}
where the smooth penalized part is defined as $\Psi_{\epsilon}
\triangleq
R_p
-
\frac{\rho_p}{2}
\sum_{k=1}^{K}
\tilde v_{p,k}^2
-
\frac{\rho_c}{2}
\sum_{g=1}^{G}
\tilde v_{c,g}^2$, where $\rho_p, \rho_c>0$ are penalty parameters for the corresponding rate constraints, respectively.

The explicit expression of $\nabla_{\mathbf F^*}\Psi_{\epsilon}$ can be derived as shown in Appendix~\ref{app:grad}. Since $\Psi_{\epsilon}$ is continuously differentiable and the transmit-power constraint defines a compact feasible set, $\nabla_{\mathbf F^*}\Psi_{\epsilon}$ is Lipschitz continuous with some constant $L_{\Psi}>0$~\cite{ristitdof}. Hence, by denoting $\mathbf F^{(t)}$ the hybrid precoder at $t$th AO iteration, the following proximal lower-bound holds:
\begin{equation}
\label{eq:smooth_penalty_mm_lower_bound}
\Psi_{\epsilon}
\ge
\Psi_{\epsilon}(\mathbf F^{(t)})
+
2\Re\left\{
\mathrm{tr}
\left[
\mathbf G_{\Psi}^{(t)*}
(\mathbf F-\mathbf F^{(t)})
\right]
\right\}-
L_{\Psi}
\|\mathbf F-\mathbf F^{(t)}\|_F^2,
\end{equation}
where $\mathbf G_{\Psi}^{(t)}
\triangleq
\nabla_{\mathbf F^*}\Psi_{\epsilon}(\mathbf F^{(t)})$. Substituting~\eqref{eq:smooth_penalty_mm_lower_bound} into~\eqref{prob:F_block_smooth_penalized} and discarding constants independent
of $\mathbf F$, we obtain
\begin{equation}
\label{prob:F_smooth_penalty_surrogate}
\begin{aligned}
&\max_{\mathbf F_{\rm RF},\mathbf F_{\rm BB}} 
2\Re\left\{
\mathrm{tr}
\left[
\mathbf G_{\Psi}^{(t)*}\mathbf F
\right]
\right\}-L_{\Psi}
\|\mathbf F-\mathbf F^{(t)}\|_F^2\\
&~~~~~~~~~~~-\frac{\lambda }{\eta_{\rm PA}}
\|\mathbf F_{\rm DMA}\mathbf F\|_F^2
\\
&\mathrm{s.t.}~
\mathbf F=\mathbf F_{\rm RF}\mathbf F_{\rm BB}, \mathbf F_{\rm RF}\in\mathcal F_{\rm RF}, 
\|\mathbf F_{\rm DMA}\mathbf F\|_F^2\le P_{\max}.
\end{aligned}
\end{equation}
Completing the square, define the target precoder as $\mathbf F_{\rm FD}^{(t)}
\triangleq
\mathbf F^{(t)}
+
\frac{1}{L_{\Psi}}
\mathbf G_{\Psi}^{(t)}$. Then the objective of~\eqref{prob:F_smooth_penalty_surrogate} can be rewritten as
\begin{equation}
\label{eq:smooth_penalty_square_step1}
\begin{aligned}
&2\Re\left\{
\mathrm{tr}
\left[
\mathbf G_{\Psi}^{(t)*}\mathbf F
\right]
\right\}
-
L_{\Psi}
\|\mathbf F-\mathbf F^{(t)}\|_F^2-
\frac{\lambda }{\eta_{\rm PA}}
\|\mathbf F_{\rm DMA}\mathbf F\|_F^2
\\
&=
-L_{\Psi}\|\mathbf F\|_F^2
+
2\Re\left\{
\mathrm{tr}
\left[
\left(
\mathbf G_{\Psi}^{(t)}
+
L_{\Psi}\mathbf F^{(t)}
\right)^*
\mathbf F
\right]
\right\}
\\
&~~~~-
\frac{\lambda }{\eta_{\rm PA}}
\|\mathbf F_{\rm DMA}\mathbf F\|_F^2
+
{\rm const.},\\
&=
-L_{\Psi}
\left\|
\mathbf F-\mathbf F_{\rm FD}^{(t)}
\right\|_F^2
-
\frac{\lambda }{\eta_{\rm PA}}
\|\mathbf F_{\rm DMA}\mathbf F\|_F^2
+
{\rm const.},
\end{aligned}
\end{equation}
where ${\rm const.}$ denotes terms independent of $\mathbf F$ herein. Hence, maximizing~\eqref{eq:smooth_penalty_square_step1} is equivalent to minimizing
\begin{equation}
\label{eq:smooth_penalty_equiv_min_F}
\left\|
\mathbf F_{\rm FD}^{(t)}
-
\mathbf F
\right\|_F^2
+
\frac{\lambda }{L_{\Psi}\eta_{\rm PA}}
\left\|
\mathbf F_{\rm DMA}\mathbf F
\right\|_F^2.
\end{equation}
Using $\mathbf F=\mathbf F_{\rm RF}\mathbf F_{\rm BB}$ and defining $\mu
\triangleq
\frac{\lambda }{L_{\Psi}\eta_{\rm PA}}$,~\eqref{prob:F_smooth_penalty_surrogate} is:
\begin{equation}
\label{prob:hybrid_update_smooth_penalty}
\begin{aligned}
&\min_{\mathbf F_{\rm RF},\mathbf F_{\rm BB}} 
\left\|
\mathbf F_{\rm FD}^{(t)}
-
\mathbf F_{\rm RF}\mathbf F_{\rm BB}
\right\|_F^2
+
\mu
\left\|
\mathbf F_{\rm DMA}
\mathbf F_{\rm RF}
\mathbf F_{\rm BB}
\right\|_F^2
\\
&\mathrm{s.t.} ~
\mathbf F_{\rm RF}\in\mathcal F_{\rm RF},~
\left\|
\mathbf F_{\rm DMA}
\mathbf F_{\rm RF}
\mathbf F_{\rm BB}
\right\|_F^2
\le P_{\max}.
\end{aligned}
\end{equation}

\subsubsection{Update of $\mathbf F_{\rm BB}$}\label{upbb}
The objective of~\eqref{prob:hybrid_update_smooth_penalty} is equivalently written as $\left\|
\bar{\mathbf F}_{\rm opt}^{(t)}
-
\bar{\mathbf F}_{\rm RF}\mathbf F_{\rm BB}
\right\|_F^2$, where $\bar{\mathbf F}_{\rm opt}^{(t)}
=
\begin{bmatrix}
\mathbf F_{\rm FD}^{(t)}
\\
\mathbf 0_{N_{\rm rad}\times N_s}
\end{bmatrix}$ and $\bar{\mathbf F}_{\rm RF}
=
\begin{bmatrix}
\mathbf F_{\rm RF}
\\
\sqrt{\mu}\mathbf F_{\rm DMA}\mathbf F_{\rm RF}
\end{bmatrix}$. Hence for fixed $\mathbf F_{\rm RF}$, $\mathbf F_{\rm BB}$ is updated by solving
\begin{equation}
\label{prob:fbb_update_penalty}
\min_{\mathbf F_{\rm BB}} 
\left\|
\bar{\mathbf F}_{\rm opt}^{(t)}
-
\bar{\mathbf F}_{\rm RF}\mathbf F_{\rm BB}
\right\|_F^2~
\mathrm{s.t.}
\left\|
\mathbf F_{\rm DMA}
\mathbf F_{\rm RF}
\mathbf F_{\rm BB}
\right\|_F^2
\le P_{\max}.
\end{equation}
The Lagrangian of~\eqref{prob:fbb_update_penalty} is $\mathcal L(\mathbf F_{\rm BB},\nu)
=
\left\|
\bar{\mathbf F}_{\rm opt}^{(t)}
-
\bar{\mathbf F}_{\rm RF}\mathbf F_{\rm BB}
\right\|_F^2+
\nu
\left(
\left\|
\mathbf F_{\rm DMA}
\mathbf F_{\rm RF}
\mathbf F_{\rm BB}
\right\|_F^2
-
P_{\max}
\right)$, where $\nu\ge0$ is the Lagrange multiplier. By taking the derivative with respect to $\mathbf F_{\rm BB}^*$ and setting it to zero:
\begin{equation}
\label{eq:fbb_solution_penalty}
\mathbf F_{\rm BB}(\nu)
=
\left(
\bar{\mathbf F}_{\rm RF}^*
\bar{\mathbf F}_{\rm RF}
+
\nu
\mathbf F_{\rm RF}^*
\mathbf F_{\rm DMA}^*
\mathbf F_{\rm DMA}
\mathbf F_{\rm RF}
\right)^{-1}
\bar{\mathbf F}_{\rm RF}^*
\bar{\mathbf F}_{\rm opt}^{(t)}.
\end{equation}
If $\mathbf F_{\rm BB}(0)$ satisfies the transmit-power constraint, we set $\nu^\star=0$. Otherwise, since $\mathbf F_{\rm BB} (\nu)$ monotonically decreases with $\nu$, $\nu^\star$ is found by bisection such that $\left\|
\mathbf F_{\rm DMA}
\mathbf F_{\rm RF}
\mathbf F_{\rm BB}(\nu^\star)
\right\|_F^2
=
P_{\max}$. Then, we update $\mathbf F_{\rm BB}^{(t+1)}
\leftarrow
\mathbf F_{\rm BB}(\nu^\star)$.

\subsubsection{Update of $\mathbf F_{\rm RF}$}\label{uprf}
\label{subsubsec:update_frf}
For fixed $\mathbf F_{\rm BB}^{(t+1)}$, the analog RF precoder update is given by
\begin{equation}
\label{prob:frf_update_manifold}
\begin{aligned}
&\min_{\mathbf F_{\rm RF}}
\left\|
\mathbf F_{\rm FD}^{(t)}
-
\mathbf F_{\rm RF}\mathbf F_{\rm BB}^{(t+1)}
\right\|_F^2
+
\mu
\left\|
\mathbf F_{\rm DMA}
\mathbf F_{\rm RF}
\mathbf F_{\rm BB}^{(t+1)}
\right\|_F^2
\\
&\mathrm{s.t.}~
\mathbf F_{\rm RF}\in\mathcal F_{\rm RF},
~
\left\|
\mathbf F_{\rm DMA}
\mathbf F_{\rm RF}
\mathbf F_{\rm BB}^{(t+1)}
\right\|_F^2
\le P_{\max}.
\end{aligned}
\end{equation}
We update $\mathbf F_{\rm RF}$ using RCG optimization~\cite{hbyx,Rieman2}, with the detail given in Appendix~\ref{app:rcg}. After convergence of the RCG iterations with index $q_{\rm end}$, we update $\mathbf F_{\rm RF}^{(t+1)}
\leftarrow
\mathbf F_{\rm RF}^{[q_{\rm end}]}$, and the hybrid precoder becomes $\mathbf F^{(t+1)}
=
\mathbf F_{\rm RF}^{(t+1)}
\mathbf F_{\rm BB}^{(t+1)}$.

\subsection{Update of $\mathbf F_{\rm DMA}$}
\label{updma}
\label{subsec:dma_update}

For fixed $\mathbf F_{\rm RF}$, $\mathbf F_{\rm BB}$, $\mathbf c$, and $\mathbf u$, the update of $\mathbf F_{\rm DMA}$ is associated with the following subproblem, consistent with~\eqref{prob:F_block_smooth_penalized}:
\begin{equation}
\label{prob:dma_block_original}
\begin{aligned}
&\max_{\mathbf F_{\rm DMA}}~
\Psi_\epsilon
-
\frac{\lambda}{\eta_{\rm PA}}
\left\|
\mathbf F_{\rm DMA}\mathbf F
\right\|_F^2
\\
\mathrm{s.t.}~
&
\mathbf F_{\rm DMA}\in\mathcal F_{\rm DMA},
~
\left\|
\mathbf F_{\rm DMA}\mathbf F
\right\|_F^2
\le P_{\max}.
\end{aligned}
\end{equation}
Similar to~\eqref{eq:smooth_penalty_mm_lower_bound}, around $\mathbf F_{\rm DMA}^{(t)}$ at the $t$th iteration, we construct the following proximal MM lower-bound:
\begin{equation}
\begin{aligned}
\Psi_\epsilon
\ge&
\Psi_\epsilon(\mathbf F_{\rm DMA}^{(t)})
+
2\Re\left\{
\mathrm{tr}
\left[
\mathbf G_{\rm DMA}^{(t)*}
\left(
\mathbf F_{\rm DMA}-\mathbf F_{\rm DMA}^{(t)}
\right)
\right]
\right\}
\\
&-
L_D
\left\|
\mathbf F_{\rm DMA}-\mathbf F_{\rm DMA}^{(t)}
\right\|_F^2,
\end{aligned}
\label{eq:dma_mm_lower_bound}
\end{equation}
where $\mathbf G_{\rm DMA}^{(t)}
\triangleq
\nabla_{\mathbf F_{\rm DMA}^*}
\Psi_\epsilon(\mathbf F_{\rm DMA}^{(t)})$ and $L_D>0$ is the corresponding Lipschitz constant.\footnote{By letting $\mathbf B_k
\triangleq
\mathbf h_{k,u_k}
\mathbf h_{k,u_k}^*$,
$\mathbf W_i
\triangleq
\mathbf w_i\mathbf w_i^*$, and
$\mathbf W_{c,g}
\triangleq
\mathbf w_{c,g}\mathbf w_{c,g}^*$,
we have
$|\bar{\mathbf h}_{k,u_k}^*\mathbf w_i|^2
=
\mathrm{tr}
\left(
\mathbf B_k
\mathbf F_{\rm DMA}
\mathbf W_i
\mathbf F_{\rm DMA}^*
\right)$
and
$|\bar{\mathbf h}_{k,u_k}^*\mathbf w_{c,g}|^2
=
\mathrm{tr}
\left(
\mathbf B_k
\mathbf F_{\rm DMA}
\mathbf W_{c,g}
\mathbf F_{\rm DMA}^*
\right)$.
Hence,
$\nabla_{\mathbf F_{\rm DMA}^*}
|\bar{\mathbf h}_{k,u_k}^*\mathbf w_i|^2
=
\mathbf B_k
\mathbf F_{\rm DMA}
\mathbf W_i$
and
$\nabla_{\mathbf F_{\rm DMA}^*}
|\bar{\mathbf h}_{k,u_k}^*\mathbf w_{c,g}|^2
=
\mathbf B_k
\mathbf F_{\rm DMA}
\mathbf W_{c,g}$.
Accordingly,
$\nabla_{\mathbf F_{\rm DMA}^*}R_{p,k}$,
$\nabla_{\mathbf F_{\rm DMA}^*}R_{c,k}$, and
$\nabla_{\mathbf F_{\rm DMA}^*}\Psi_\epsilon$
can be obtained similarly to Appendix~\ref{app:grad}.}
By substituting~\eqref{eq:dma_mm_lower_bound} into~\eqref{prob:dma_block_original} and discarding the terms independent of $\mathbf F_{\rm DMA}$, we obtain:
\begin{equation}
\label{prob:dma_surrogate_max2}
\begin{aligned}
\max_{\mathbf F_{\rm DMA}}~&
2\Re\left\{
\mathrm{tr}
\left[
\mathbf G_{\rm DMA}^{(t)*}
\mathbf F_{\rm DMA}
\right]
\right\}
-
L_D
\left\|
\mathbf F_{\rm DMA}
-
\mathbf F_{\rm DMA}^{(t)}
\right\|_F^2
\\
&-
\frac{\lambda}{\eta_{\rm PA}}
\left\|
\mathbf F_{\rm DMA}\mathbf F
\right\|_F^2
\\
\mathrm{s.t.}~
&
\mathbf F_{\rm DMA}\in\mathcal F_{\rm DMA},
~
\left\|
\mathbf F_{\rm DMA}\mathbf F
\right\|_F^2
\le P_{\max}.
\end{aligned}
\end{equation}
The first two terms in~\eqref{prob:dma_surrogate_max2} can be rewritten as
\begin{equation}
\label{eq:dma_square_completion}
\begin{aligned}
&
2\Re\left\{
\mathrm{tr}
\left[
\mathbf G_{\rm DMA}^{(t)*}
\mathbf F_{\rm DMA}
\right]
\right\}
-
L_D
\left\|
\mathbf F_{\rm DMA}
-
\mathbf F_{\rm DMA}^{(t)}
\right\|_F^2
\\
&=
-L_D
\left\|
\mathbf F_{\rm DMA}
-
\left(
\mathbf F_{\rm DMA}^{(t)}
+
\frac{1}{L_D}
\mathbf G_{\rm DMA}^{(t)}
\right)
\right\|_F^2
+
{\rm const.}
\end{aligned}
\end{equation}
where $\rm const.$ are the constants independent of $\mathbf F_{\rm DMA}$ herein. Therefore,~\eqref{prob:dma_surrogate_max2} is equivalent to
\begin{equation}
\label{prob:dma_surrogate_min_constrained}
\begin{aligned}
&\min_{\mathbf F_{\rm DMA}}~
\left\|
\mathbf F_{\rm DMA}
-
\mathbf Z_{\rm DMA}^{(t)}
\right\|_F^2
+
\alpha_D
\left\|
\mathbf F_{\rm DMA}\mathbf F
\right\|_F^2
\\
&\mathrm{s.t.}~
\mathbf F_{\rm DMA}\in\mathcal F_{\rm DMA},
~
\left\|
\mathbf F_{\rm DMA}\mathbf F
\right\|_F^2
\le P_{\max},
\end{aligned}
\end{equation}
where $\mathbf Z_{\rm DMA}^{(t)}
\triangleq
\mathbf F_{\rm DMA}^{(t)}
+
\frac{1}{L_D}
\mathbf G_{\rm DMA}^{(t)}$ and $\alpha_D
\triangleq
\frac{\lambda}{L_D\eta_{\rm PA}}$.

Problem~\eqref{prob:dma_surrogate_min_constrained} is still difficult to solve due to the non-convex $\mathcal F_{\rm DMA}$. To obtain a tractable update, we relax $\mathcal F_{\rm DMA}$ but retain both the block-diagonal structure and the amplitude. Specifically, let $\mathcal B$ denote the set of block-diagonal matrices with the same structure as $\mathbf F_{\rm DMA}$, and define $\mathcal B_{\eta}
\triangleq
\left\{
\mathbf F_{\rm DMA}:
\mathbf F_{\rm DMA}\in\mathcal B,
~
|f_{\ell,n}|\le |\eta_{\ell,n}|~(\forall \ell,n)
\right\}$. Then, by introducing the Lagrange multiplier $\nu_D\ge0$, the auxiliary update for a given $\nu_D$ becomes
\begin{equation}
\label{prob:dma_aux_block_revised}
\begin{aligned}
&\min_{\mathbf F_{\rm DMA}}
\left\|
\mathbf F_{\rm DMA}
-
\mathbf Z_{\rm DMA}^{(t)}
\right\|_F^2
+
(\alpha_D+\nu_D)
\left\|
\mathbf F_{\rm DMA}\mathbf F
\right\|_F^2\\
&\mathrm{s.t.}~\mathbf F_{\rm DMA}\in\mathcal B_\eta.
\end{aligned}
\end{equation}

Due to the block-diagonal structure, the objective in~\eqref{prob:dma_aux_block_revised} is separable across DMA subarrays. Let $\mathbf z_{{\rm DMA},n}^{(t)}$ denote the subvector corresponding to $\mathbf f_{{\rm DMA},n}$, and let $\mathbf f_{n,:}\in\mathbb C^{1\times N_s}$ denote the $n$th row of $\mathbf F$. Then, for each $n$, we solve
\begin{equation}
\label{prob:dma_aux_subarray_revised}
\begin{aligned}
&\min_{\mathbf f_{{\rm DMA},n}}
\left\|
\mathbf f_{{\rm DMA},n}
-
\mathbf z_{{\rm DMA},n}^{(t)}
\right\|_2^2
+
(\alpha_D+\nu_D)
\|\mathbf f_{n,:}\|_2^2
\left\|
\mathbf f_{{\rm DMA},n}
\right\|_2^2
\\
&\mathrm{s.t.}~
|f_{\ell,n}|\le |\eta_{\ell,n}|~(\forall \ell).
\end{aligned}
\end{equation}
Let $a_n(\nu_D)
\triangleq
1+
(\alpha_D+\nu_D)
\|\mathbf f_{n,:}\|_2^2$. Then,~\eqref{prob:dma_aux_subarray_revised} can be decomposed into independent scalar problems as
\begin{equation}
\label{prob:dma_aux_scalar}
\begin{aligned}
\min_{f_{\ell,n}}~
a_n(\nu_D)|f_{\ell,n}|^2
-
2\Re\left\{
z_{\ell,n}^{(t)*}f_{\ell,n}
\right\}~\mathrm{s.t.}~
|f_{\ell,n}|\le |\eta_{\ell,n}|,
\end{aligned}
\end{equation}
where $z_{\ell,n}^{(t)}$ is the $\ell$th element of $\mathbf z_{{\rm DMA},n}^{(t)}$, and the constant terms independent of $f_{\ell,n}$ are omitted. The Lagrangian of~\eqref{prob:dma_aux_scalar} is given by $\mathcal L_d
=
a_n(\nu_D)|f_{\ell,n}|^2
-
2\Re\left\{
z_{\ell,n}^{(t)*}f_{\ell,n}
\right\}
+
\mu_{\ell,n}
\left(
|f_{\ell,n}|^2
-
|\eta_{\ell,n}|^2
\right)$, where $\mu_{\ell,n}\ge0$ is the Lagrange multiplier. By applying the Karush-Kuhn-Tucker (KKT) conditions~\cite{boyd}, we have $\left(
a_n(\nu_D)+\mu_{\ell,n}
\right)
f_{\ell,n}
=
z_{\ell,n}^{(t)}$, with complementary slackness: $\mu_{\ell,n}
\left(
|f_{\ell,n}|^2
-
|\eta_{\ell,n}|^2
\right)
=0$. Hence, the optimal auxiliary solution for a given $\nu_D$ is obtained as
\begin{equation}
\label{fenu}
\tilde f_{\ell,n}(\nu_D)
=
\min\left\{
\frac{1}{a_n(\nu_D)}, \frac{|\eta_{\ell,n}|}{|z_{\ell,n}^{(t)}|}
\right\}
z_{\ell,n}^{(t)}.
\end{equation}
Collecting $\{\tilde f_{\ell,n}(\nu_D)\}$ yields the auxiliary $\widetilde{\mathbf F}_{\rm DMA}(\nu_D)$. If $\left\| \widetilde{\mathbf F}_{\rm DMA}(0)
\mathbf F
\right\|_F^2
\le P_{\max}$, $\nu_D^\star=0$. Otherwise, $\nu_D^\star$ is found by bisection such that $\left\|
\widetilde{\mathbf F}_{\rm DMA}(\nu_D^\star)
\mathbf F
\right\|_F^2
=
P_{\max}$.

Thereafter, we set $\widetilde{\mathbf F}_{\rm DMA}
=
\widetilde{\mathbf F}_{\rm DMA}(\nu_D^\star)$, and $\tilde f_{\ell,n}$ is mapped onto $\mathcal F_{\rm DMA}$. Specifically, for each $\tilde f_{\ell,n}$, we solve~\cite{dma1}
\begin{equation}
\label{eq:dma_projection_revised}
\phi_{\ell,n}^{\star}=
\argmin_{\phi\in[0,2\pi)}
\left|
\eta_{\ell,n}
\frac{-j+e^{j\phi}}{2}
-
\tilde f_{\ell,n}
\right|^2
=
\arg\left(
\frac{2\tilde f_{\ell,n}}{\eta_{\ell,n}}
+j
\right).
\end{equation}
Then, the DMA coefficient is updated as $f_{\ell,n}
\leftarrow
\eta_{\ell,n}
\frac{-j+e^{j\phi_{\ell,n}^{\star}}}{2}$. If the transmit-power constraint is violated after~\eqref{eq:dma_projection_revised}, $\nu_D$ is further increased through bisection until the constraint is satisfied.

\subsection{Overall Framework, Convergence, and Complexity}
\label{subsec:overall_algorithm}
The overall proposed Dinkelbach-AO framework is summarized in Algorithm~\ref{alg:overall_ao},\footnote{For initialization, $\mathbf F_{\rm RF}, \mathbf F_{\rm DMA}$ and $\mathbf u$ are initialized within their respective constraints, and $\mathbf F_{\rm BB}$ is normalized to satisfy the transmit-power constraint. A Phase-I procedure jointly optimizes $\mathbf F_{\rm BB}$, $\mathbf c$, and nonnegative QoS slacks $\boldsymbol\xi\triangleq [\xi_1\cdots \xi_K]^{\rm T}$ by minimizing $\sum_{k=1}^K \xi_k$ while enforcing all remaining constraints~\cite{boyd}. Initialization is then accepted only after verifying all original constraints in~\eqref{prob:fas_tri_hybrid_grs}. For conciseness, only the essential initialization steps are described here.} where $\mathcal J_{\lambda^{(m)}}^{(t)}\triangleq
\sum_{k=1}^{K}
\left(
R_{p,k}
+
C_k^{[t]}
\right)-
\lambda^{(m)}
\left(
\frac{
\left\|
\mathbf F_{\rm DMA}^{[t]}
\mathbf F_{\rm RF}^{[t]}
\mathbf F_{\rm BB}^{[t]}
\right\|_F^2
}{\eta_{\rm PA}}
+
P_{\rm ex}
\right)$. Herein, the $\mathbf c$-subproblem is optimally solved, and the $\mathbf u$-subproblem performs a one-dimensional search over $\mathcal U_k$ by~\eqref{eq:fas_port_update}, which does not decrease the objective with respect to $\mathbf u$. The update of $\mathbf F$ is based on an MM lower-bound and RCG-based manifold optimization, thereby ensuring a non-decreasing surrogate objective~\cite{boyd,hbyx}. Although the update of $\mathbf F_{\rm DMA}$ involves the projection in~\eqref{eq:dma_projection_revised}, $\mathcal F_{\rm DMA}$ is compact and the resulting objective sequence $\{\mathcal J_{\lambda^{(m)}}^{(t)}\}_t$ is bounded above. Hence, the inner AO procedure converges to a stable stationary point in practice, which will be verified numerically in Section~\ref{simres}. The outer Dinkelbach iteration then converges to a stationary solution of~\eqref{prob:fas_tri_hybrid_grs}~\cite{Din}.

The computational complexity consists of two parts: i) the off-line correlated FAS channel generation based on the variable block-correlation model, and ii) the proposed Dinkelbach-AO optimization procedure. For the channel-generation stage, constructing $\boldsymbol\Sigma_k$ and obtaining its eigendecomposition for the variable block-correlation design require $\mathcal O(N_F^3)$ complexity for each user $k$. The subsequent block assignment and evaluation of $\{\tilde\rho_{k,d}\}_{d=1}^{D_k}$ incur at most $\mathcal O(N_FD_k)$ operations. In addition, generating $\mathbf H_k=\hat{\boldsymbol\Sigma}_k^{1/2}\tilde{\mathbf H}_k$ requires matrix multiplication complexity $\mathcal O(N_F^2N_{\rm rad})$. Therefore, the overall off-line channel-generation complexity becomes $\mathcal O\left(
KN_F^3
+
N_F\sum_{k=1}^KD_k
+
KN_F^2N_{\rm rad}
\right)$.

Thereafter, the update of $\mathbf c$ via LP requires complexity $\mathcal O(K^{3.5})$~\cite{boyd}, while the update of $\mathbf u$ incurs $\mathcal O(KN_FN_tN_s)$ complexity due to the search over $\mathcal N_F$. The update of $\mathbf F_{\rm BB}$ requires matrix inversion and bisection search with complexity $\mathcal O\left(
I_{\rm bi}
\left(
N_{\rm RF}^{3}
+
N_{\rm RF}^{2}N_s
+
N_{\rm rad}N_s
\right)
\right)$, where $I_{\rm bi}$ denotes the number of associated bisections. The update of $\mathbf F_{\rm RF}$ based on RCG requires $\mathcal O\left(
I_{\rm RCG}
\left[
N_t
+
I_{\rm Arm}
\left(
N_tN_s
+
N_{\rm rad}N_s
\right)
\right]
\right)$ complexity due to repeated gradient evaluations and Armijo line searches, where $I_{\rm RCG}$ and $I_{\rm Arm}$ denote the numbers of RCG iterations and average Armijo backtracking iterations, respectively. In addition, the update of $\mathbf F_{\rm DMA}$ requires repeated evaluations of $\nabla_{\mathbf F_{\rm DMA}^*}\Psi_\epsilon$, auxiliary DMA updates, and transmit-power checking, which leads to the complexity of $\mathcal O\left(I_{\rm bi,D} KN_{\rm rad}N_s \right)$, where $I_{\rm bi,D}$ denotes the number of associated bisections. Finally, the update of $\lambda$ in~\eqref{eq:dinkelbach_update} requires scalar-rate accumulation and transmit-power evaluation, resulting $\mathcal O(K+N_{\rm rad}N_s)$.

Therefore, with $I_{\rm AO}$ inner AO iterations and $I_{\rm DB}$ Dinkelbach iterations, the overall complexity scales as
\begin{equation}
\label{eq:overall_complexity_summary}
\begin{aligned}
\mathcal O\Big(
&
KN_F^3+N_F\sum_{k=1}^KD_k+KN_F^2N_{\rm rad}+I_{\rm DB}I_{\rm AO}
\Big(
K^{3.5}\\
&+
KN_FN_tN_s+
I_{\rm bi}
\left(
N_{\rm RF}^{3}
+
N_{\rm RF}^{2}N_s
+
N_{\rm rad}N_s
\right)
\\
&+
I_{\rm RCG}I_{\rm Arm}
\left(
N_tN_s
+
N_{\rm rad}N_s
\right)
+
I_{\rm bi,D}KN_{\rm rad}N_s\Big)\Big).
\end{aligned}
\end{equation}

\begin{algorithm}[t]
\caption{Proposed Dinkelbach-AO Framework}
\label{alg:overall_ao}
\begin{algorithmic}[1]
\State Generate $\{\mathbf H_k\}_{k=1}^{K}$ according to Section~\ref{subsec:fas_variable_bc_model}.
\State \textbf{Initialize:} $\mathbf F_{\rm BB}^{(0)}$, $\mathbf F_{\rm RF}^{(0)}$, $\mathbf F_{\rm DMA}^{(0)}$, $\mathbf c^{(0)}$, and $\mathbf u^{(0)}$, $\lambda^{(0)}\ge0$, tolerances $\varepsilon_{\rm DB}$ and $\varepsilon_{\rm AO}$,  $m=t=0$.
\Repeat
\State \multiline{
Initialize
$
\mathbf F_{\rm BB}^{[0]}=\mathbf F_{\rm BB}^{(m)},
~
\mathbf F_{\rm RF}^{[0]}=\mathbf F_{\rm RF}^{(m)},
~
\mathbf F_{\rm DMA}^{[0]}=\mathbf F_{\rm DMA}^{(m)},
$
$
\mathbf c^{[0]}=\mathbf c^{(m)},
~
\mathbf u^{[0]}=\mathbf u^{(m)}.
$
}

\Repeat
\State Update $\mathbf c^{[t+1]}$ and $\mathbf u^{[t+1]}$ and construct $\mathbf F_{\rm FD}^{[t]}$.
\State Update $\mathbf F_{\rm BB}^{[t+1]}, \mathbf F_{\rm RF}^{[t+1]}$, and $\mathbf F^{[t+1]}
\leftarrow 
\mathbf F_{\rm RF}^{[t+1]}
\mathbf F_{\rm BB}^{[t+1]}$. 
\State Update $\mathbf F_{\rm DMA}^{[t+1]}$, 
compute $\mathcal J_{\lambda^{(m)}}^{(t+1)}$ and $t\leftarrow t+1$.

\Until{$\left|
\mathcal J_{\lambda^{(m)}}^{(t)}
-
\mathcal J_{\lambda^{(m)}}^{(t-1)}
\right|
\le
\varepsilon_{\rm AO}$
}
\State \multiline{
Set
$
\mathbf F_{\rm BB}^{(m+1)}=\mathbf F_{\rm BB}^{[t]},
~
\mathbf F_{\rm RF}^{(m+1)}=\mathbf F_{\rm RF}^{[t]},
$
$
\mathbf F_{\rm DMA}^{(m+1)}=\mathbf F_{\rm DMA}^{[t]},~\mathbf c^{(m+1)}=\mathbf c^{[t]},~\mathbf u^{(m+1)}=\mathbf u^{[t]}.$}

\State Update $\lambda^{(m+1)}$ 
and $m\leftarrow m+1$.

\Until{$|\mathcal J_{\lambda^{(m)}}^{(t)}|\le\varepsilon_{\rm DB}$
}

\State \textbf{Output:}
$\mathbf F_{\rm BB}^{\star}$,
$\mathbf F_{\rm RF}^{\star}$,
$\mathbf F_{\rm DMA}^{\star}$,
$\mathbf c^{\star}$,
and
$\mathbf u^{\star}$.

\end{algorithmic}
\end{algorithm}

\section{Simulation Results} \label{simres}
We consider a multi-user mmWave downlink system, where an origin-centered BS employs the proposed tri-hybrid beamforming architecture (\textbf{THB with FAS} herein) with $P_{\rm in}=100$~mW, $N_t=8$, and $N_{\rm RF}=4$. For the DMA configuration, we set $M=2$, $N_{\rm uc}=4$, and $d_x=d_y=\frac{\lambda_F}{2}$. The BS serves $K=8$ users partitioned into $G=4$ groups ($N_s=K+G=12$), where $(K_1,K_2,K_3,K_4)=(3,2,2,1)$, and the height of BS and users are set as 15 and 1~m, respectively~\cite{MMM}. Users belonging to the same group are randomly distributed within a circular region of radius 10~m centered at the corresponding group center, while the group regions are non-overlapping and the distance between the BS and each group center is uniformly generated from $\mathcal U[100,120]$~m. The large-scale fading coefficient for 28~GHz mmWave channel is modeled according to~\cite[Table~I]{mmcap}, with $\forall L_k=10$. Unless otherwise specified, the FAS parameters are set to $W_F=5$ and $N_F=30$~\cite{vcfas1}, and all simulation results are averaged over $10^3$ independent Monte Carlo channel realizations.

For comparison, we consider the following baselines:
\begin{enumerate}
    \item \textbf{Fully-connected hybrid beamforming (FCHB herein):} RSMA with the conventional fully-connected hybrid beamforming architecture using the same $N_{\rm RF}$ and $N_t$ as the proposed framework, while adopting FAS at users.
    \item \textbf{Sub-connected hybrid beamforming (SCHB herein):} RSMA with the conventional sub-connected hybrid beamforming architecture under the same $N_{\rm RF}$ and $N_t$ as the proposed framework, while adopting FAS at users.
    \item \textbf{Fully-digital beamforming (FDB herein):} RSMA with fully-digital beamforming ($N_{\rm RF}\leftarrow N_t$), while adopting FAS at users.
    \item \textbf{THB with FPA:} RSMA with the tri-hybrid architecture combined with a conventional FPA at users.
    \item \textbf{SDMA-THB with FAS/FPA:}
    SDMA with the tri-hybrid transmit architecture, while adopting FAS/FPA at users.
\end{enumerate}

For all baselines, $P_c$ and $L_c$ are obtained according to~\cite[Section~V.B]{trimimo}, which accordingly determine the EE formulation and the effective $P_{\max}'$. For the F/SCHB schemes, the same overall Dinkelbach-AO framework is employed by removing the EM-domain precoding layer through $\mathbf F_{\rm DMA}=\mathbf I$ ($M=N_{\rm uc}=1$). All THB-based baselines retain $\mathbf F_{\rm DMA}$, while their FPA variants are modeled by setting $N_F=1$. The two SDMA-THB baselines are obtained by setting all common-stream precoders and $\mathbf c$ to zero, and using the resulting private-only SINR and rate expressions. For FDB, $\mathbf F_{\rm BB}$ is optimized via a WMMSE-based approach combined with Dinkelbach's transform~\cite{jparkrsma}, whereas the updates of $\mathbf c$ and $\mathbf u$ follow the same procedure adopted in the proposed framework.


\begin{figure}[t]
    \centering
    \subfloat[]{%
        \includegraphics[width=0.22\textwidth]{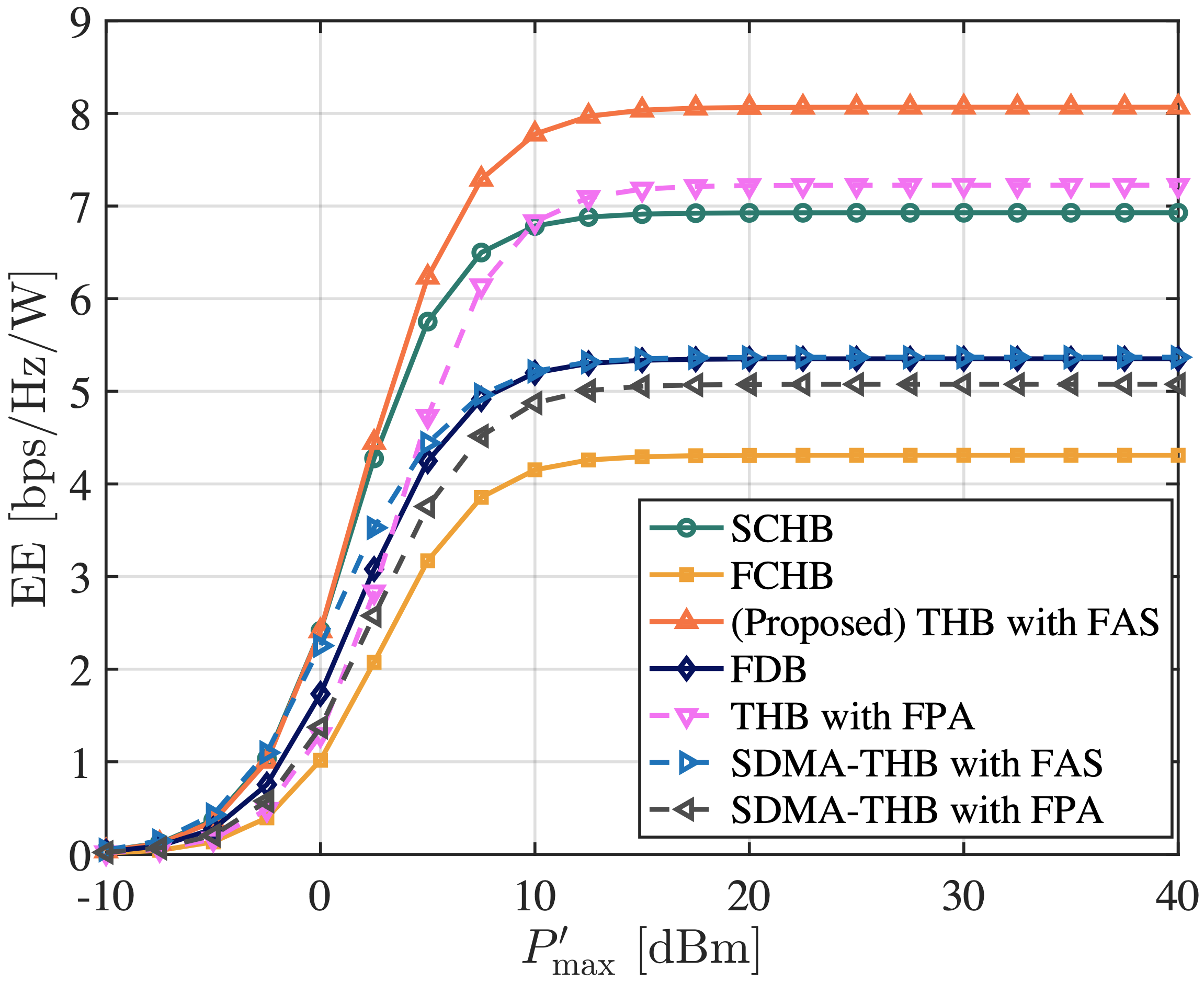}
        \label{fig_pmax}%
    }
    \subfloat[]{%
        \includegraphics[width=0.22\textwidth]{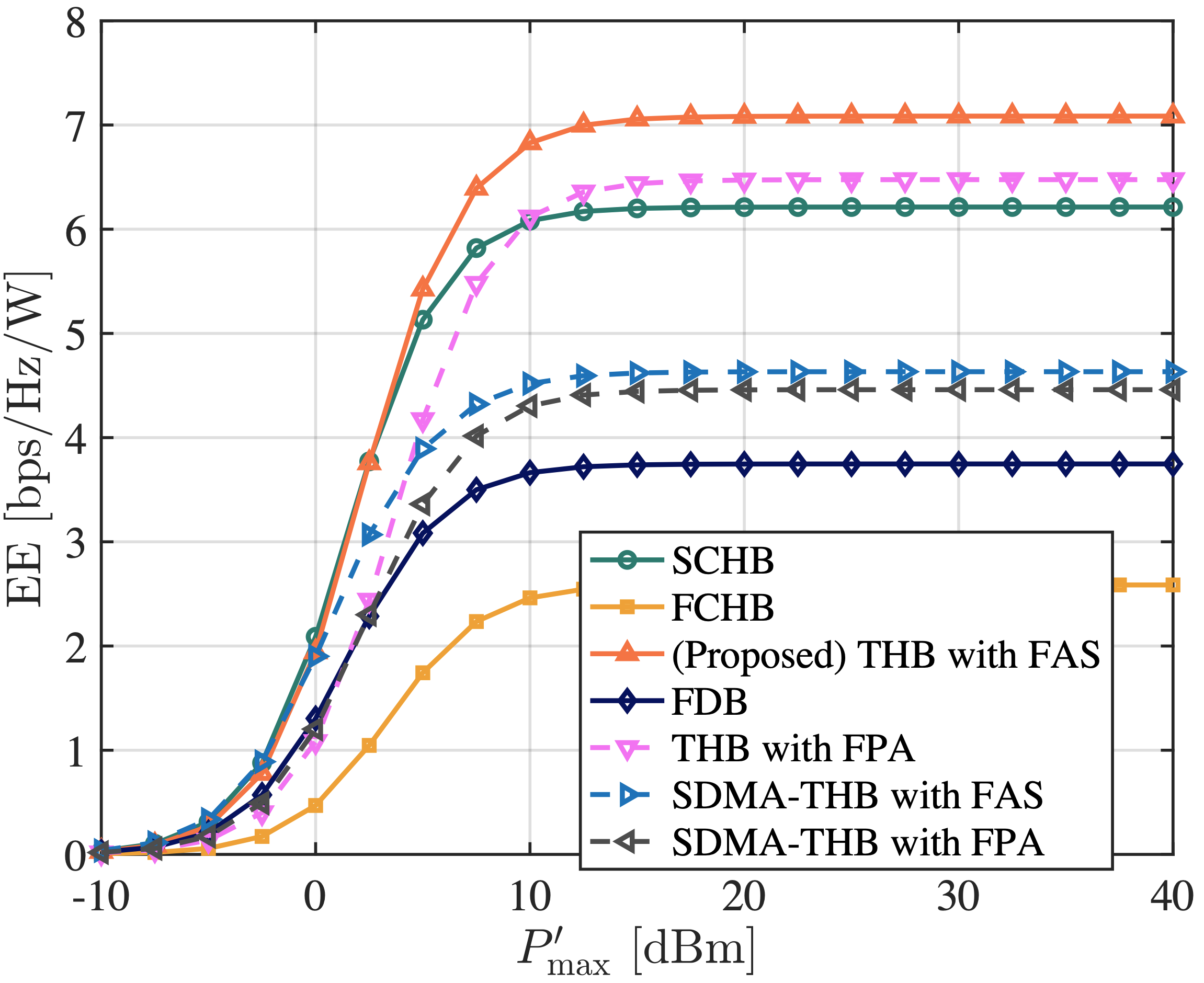}
        \label{fig_pmax22}%
    }
\caption{EE versus $P_{\rm max}'$ under (a) the default system configuration and (b) doubled configurations in $N_t, N_{\rm RF}, K~(\{K_g\}), G, M$, and $N_{\rm uc}$.}
    \label{fig_p}
\end{figure}

Fig.~\ref{fig_p} illustrates the EE performance versus $P_{\rm max}'$ under both the default and doubled configurations in $N_t, N_{\rm RF}, K~(\{K_g\}), G, M$, and $N_{\rm uc}$. Herein, the proposed THB with FAS consistently achieves the highest EE, demonstrating the effectiveness of integrating FAS into the tri-hybrid beamforming and confirming the scalability and robustness under both small and larger system configurations. In contrast, the conventional THB with FPA exhibits inferior EE compared to the FAS-enabled counterpart, which confirms that the additional spatial flexibility and aperture reconfigurability provided by FAS can significantly improve beamforming efficiency and reduce unnecessary power consumption. Moreover, the proposed THB with FAS outperform the conventional S/FCHB and FDB schemes, highlighting the advantage of the tri-hybrid structure in effectively increasing $N_{\rm rad}$ under the same power budget, thereby achieving higher beamforming gain. 
Furthermore, the proposed THB with FAS achieves higher EE than SDMA-THB with FAS/FPA, highlighting the benefit of RSMA. Although doubling the parameters provides additional spatial DoF, the resulting increase in power consumption becomes dominant under the fixed input-power budget, which leads to an overall EE degradation. 
\begin{figure}[t]
	\begin{center}
		\includegraphics[width=0.5\columnwidth,keepaspectratio]%
		{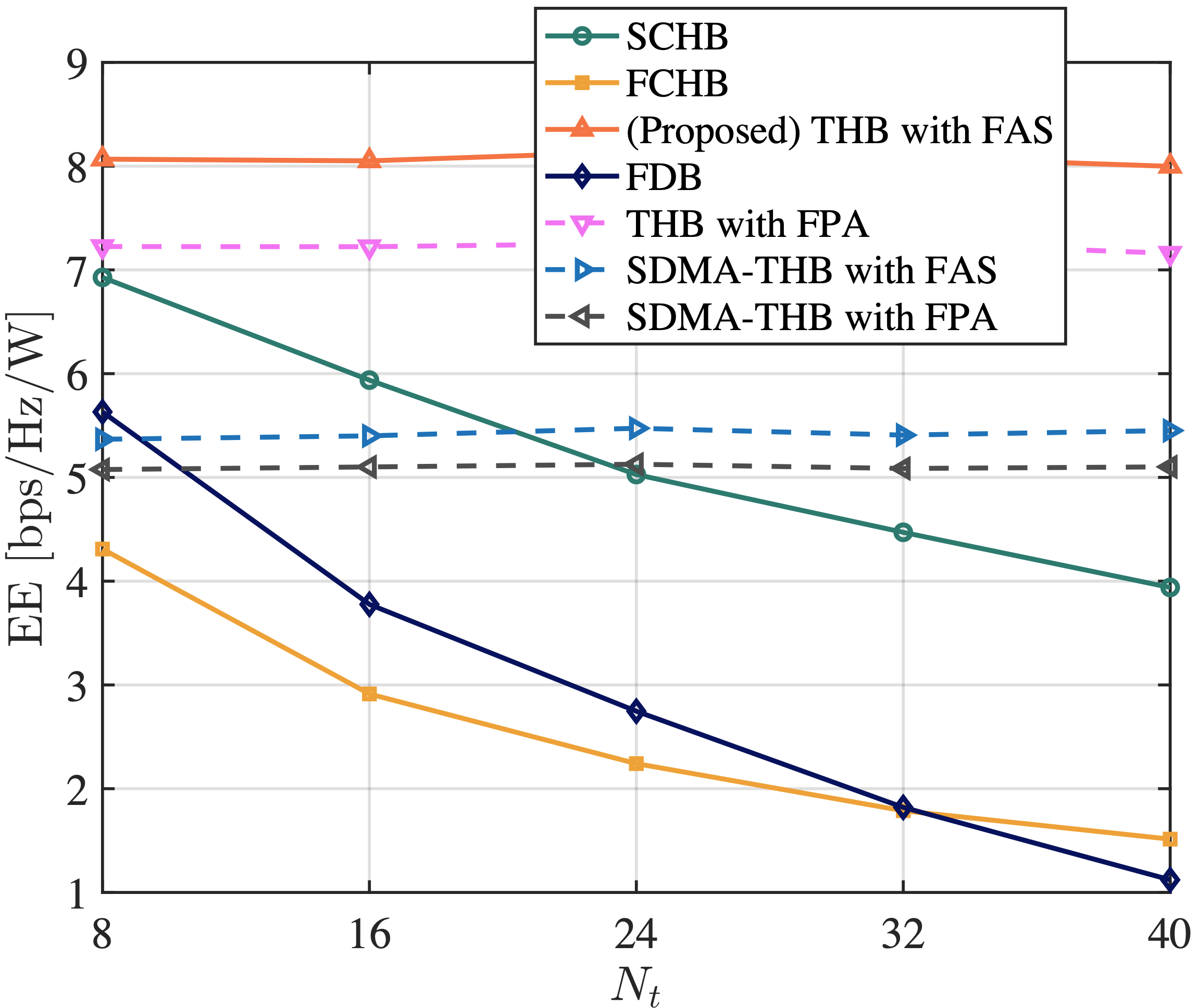}
		\caption{EE versus $N_t$.}
		\label{fig_nt}
	\end{center}
\end{figure}

Fig.~\ref{fig_nt} presents the EE performance as a function of $N_t$. The proposed THB with FAS achieves the highest EE among the considered schemes, and its advantage over THB with FPA demonstrates the benefit of incorporating fluid antenna capability at user. Its superior EE relative to both SDMA-THB benchmarks further highlights the effectiveness of stream splitting of RSMA. Moreover, the proposed THB with FAS preserves nearly constant EE as $N_t$ increases, whereas the conventional S/FCHB and FDB schemes experience a pronounced decline. This trend indicates that the proposed framework can effectively leverage the increased $N_{\rm rad}$ at BS together with RSMA and FAS at users, while avoiding substantial additional power consumption and component loss.


\begin{figure}[t]
	\begin{center}
		\includegraphics[width=0.5\columnwidth,keepaspectratio]%
		{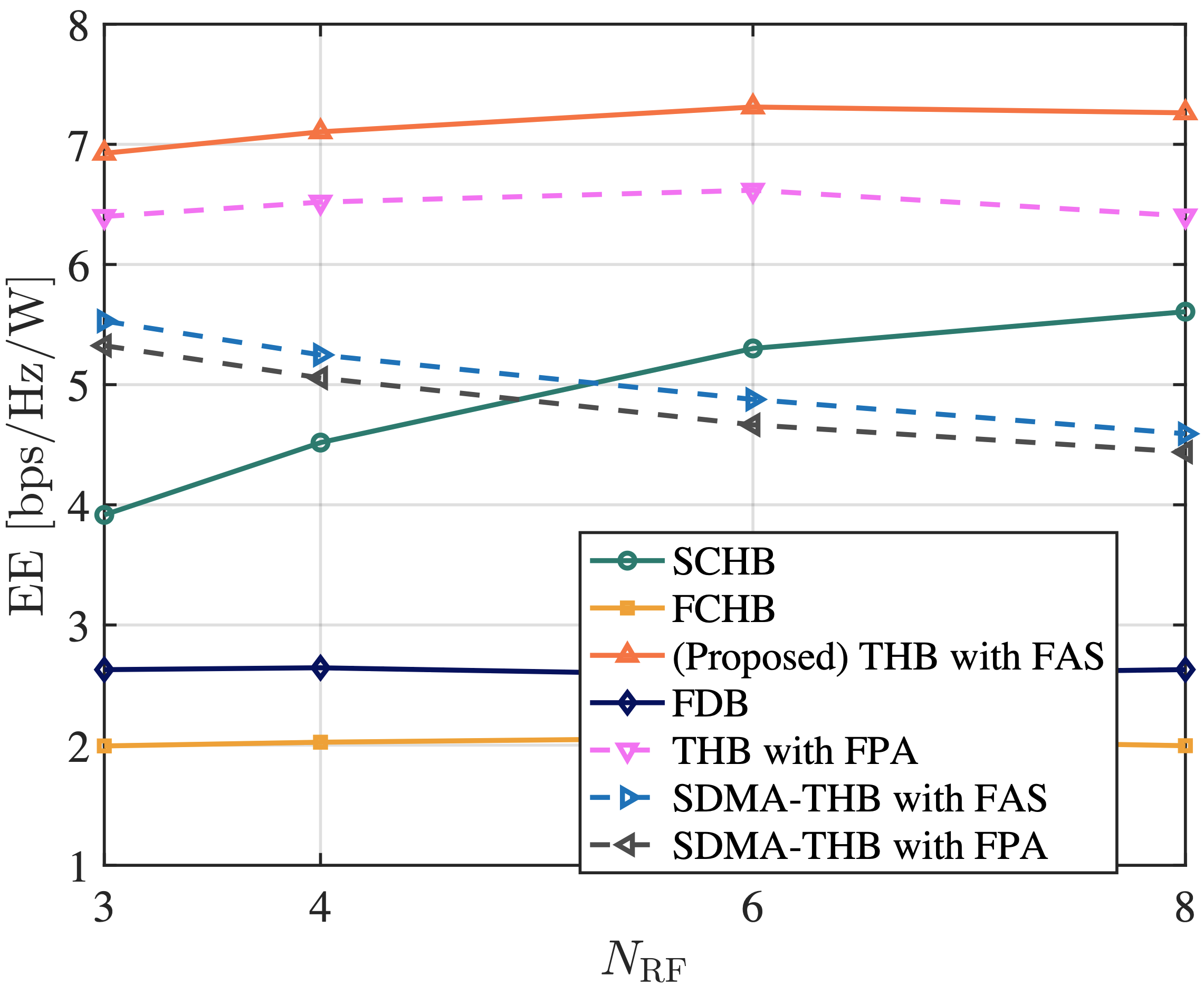}
		\caption{EE versus $N_{\rm RF}$ with $K =12, G=3, K_1=5, K_2 =4, K_3 =3, N_t=24$.}
		\label{fig_nrf}
	\end{center}
\end{figure}

Fig.~\ref{fig_nrf} illustrates the EE performance with respect to $N_{\rm RF}$, where we have modified the parameters to get sufficient candidates of $N_{\rm RF}$. It is observed that the proposed THB with FAS consistently achieves the highest EE among all considered schemes. In particular, the EE of the proposed THB with FAS moderately increases as $N_{\rm RF}$ increases from 3 to 6, owing to the enhanced spatial multiplexing capability and additional beamforming flexibility enabled by the increased dimension of $N_{\rm RF}$. Moreover, the proposed THB with FAS maintains a clear EE advantage over its FPA variant, demonstrating the additional gain achieved by FAS at users. Compared with the two SDMA-THB benchmarks, the proposed THB with FAS exhibits a widening EE advantage as $N_{\rm RF}$ increases, suggesting that RSMA exploits the additional precoding dimensions more effectively. In contrast, the conventional FCHB and FDB schemes especially exhibit substantially lower EE due to the increased hardware-related power consumption and component loss. These results confirm that the proposed THB with FAS can effectively exploit additional RF chains while preserving high EE through the combination of DMA-based tri-hybrid beamforming, RSMA, and fluid antenna capability.

\begin{figure}[t]
	\begin{center}
		\includegraphics[width=0.5\columnwidth,keepaspectratio]%
		{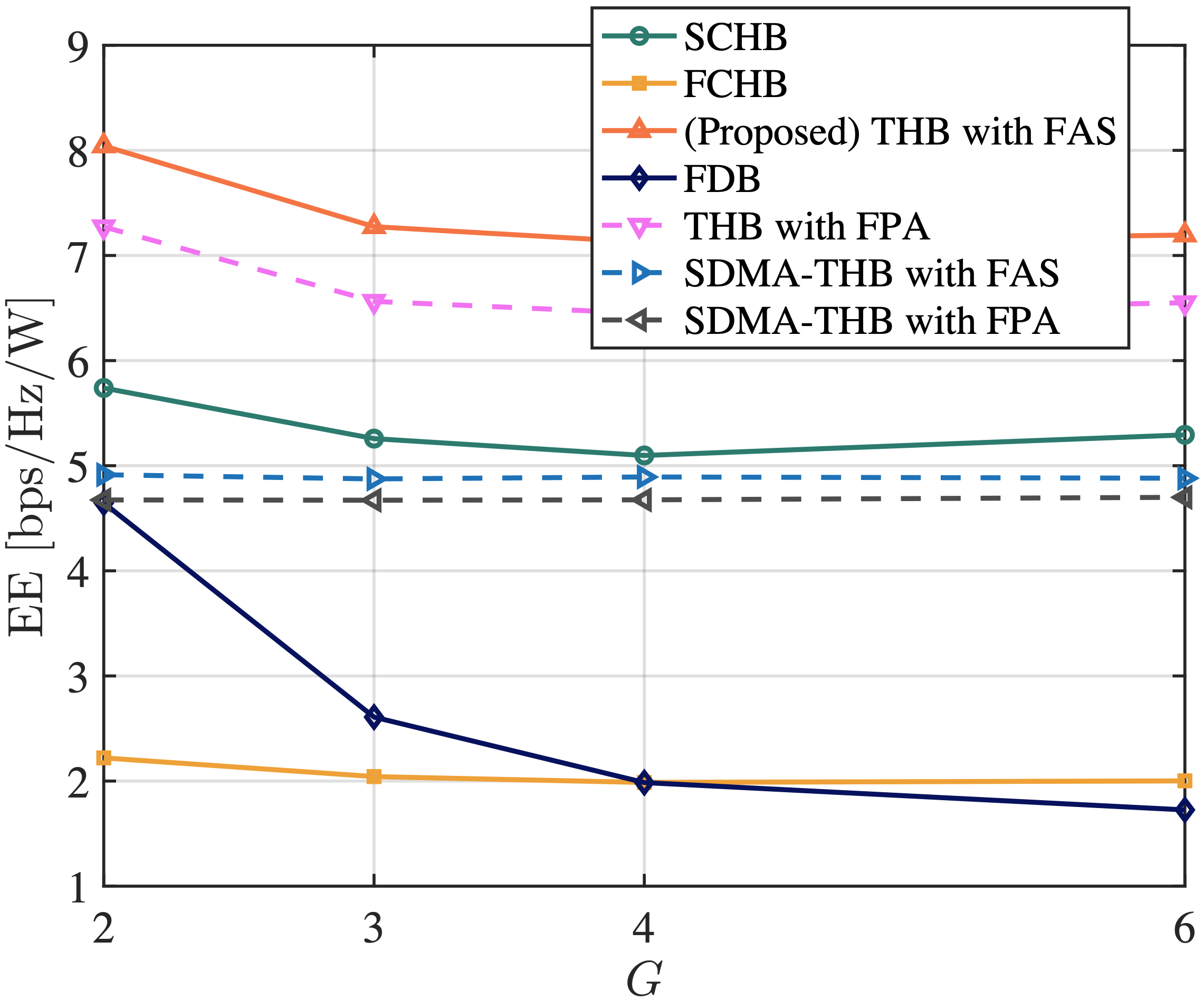}
		\caption{EE versus $G$ with $K =12, N_t=24, N_{\rm RF}=6$ and every $K_g$ is same.}
		\label{fig_g}
	\end{center}
\end{figure}

Fig.~\ref{fig_g} presents the EE performance versus $G$, where we have also modified the configuration to get sufficient candidates of $G$. As $G$ increases, the EE of all schemes gradually decreases due to the increased inter-group interference and the additional signaling overhead associated with group-common transmission. Nevertheless, the proposed THB with FAS consistently preserves the highest EE across all $G$. In particular, the performance degradation of the proposed framework remains relatively moderate compared to the conventional architectures, indicating its robustness against overloaded multi-group transmission scenarios. This behavior originates from the combination of DMA-based tri-hybrid beamforming, RSMA, and FAS, which jointly provide additional spatial flexibility for interference mitigation and effective channel enhancement. 

\begin{figure}[t]
	\begin{center}
		\includegraphics[width=0.5\columnwidth,keepaspectratio]%
		{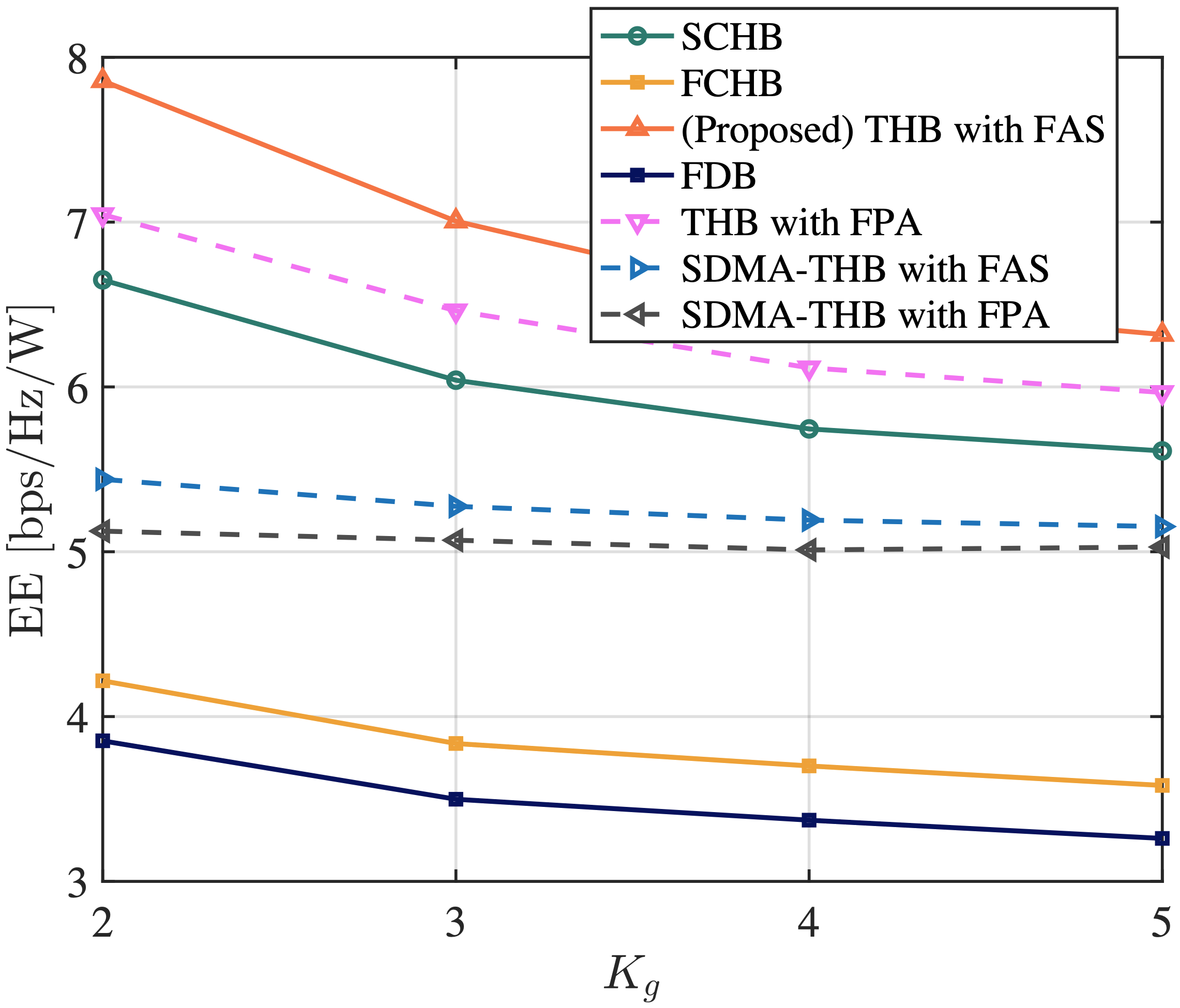}
		\caption{EE versus $K_g$ where every $K_g$ is same for all $g\in\mathcal G$.}
		\label{fig_kg}
	\end{center}
\end{figure}
Fig.~\ref{fig_kg} shows the EE performance with respect to $K_g$, where we assumed that every $K_g$ is same for all $g\in\mathcal G$. It can be observed that the EE gradually decreases for all considered schemes as $K_g$ increases, since larger groups intensify intra-group interference and increase the burden of common-stream decoding within the RSMA framework. Despite this more challenging transmission environment, the proposed THB with FAS consistently maintains the best EE performance. Its EE advantage over both SDMA-THB benchmarks persists even for larger $K_g$, supporting the benefit of RSMA for energy-efficient transmission under heavier user loading within each group. In particular, the performance gap between the proposed framework and the conventional architectures remains noticeable even for larger $K_g$, demonstrating the effectiveness of the proposed framework in handling heavily-loaded group transmission. This gain is mainly attributed to the enhanced spatial adaptability provided by FAS together with the large number of $N_{\rm rad}$ and RSMA, which improve both beamforming efficiency and interference management.

\begin{figure}[t]
	\begin{center}
		\includegraphics[width=0.5\columnwidth,keepaspectratio]%
		{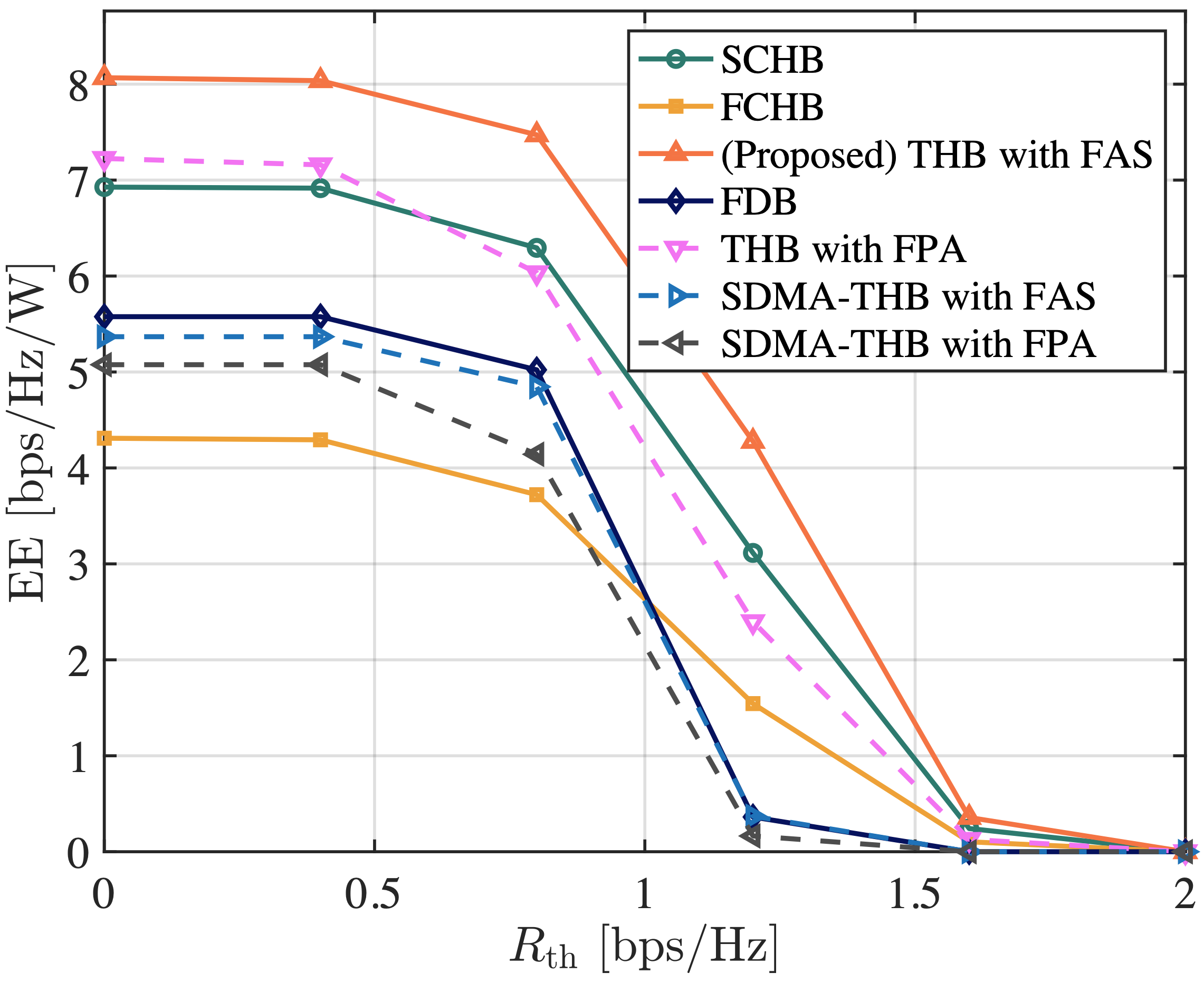}
		\caption{EE versus $R_{\rm th}$.}
		\label{fig_rth}
	\end{center}
\end{figure}
Fig.~\ref{fig_rth} depicts the EE performance with respect to $R_{\rm th}$. As $R_{\rm th}$ increases, the EE of all schemes rapidly decreases due to the stricter QoS constraints, which require larger transmit power and reduced beamforming flexibility to guarantee the target user rates. Nevertheless, the proposed THB with FAS consistently achieves the highest EE over the entire range of $R_{\rm th}$. In particular, the proposed framework preserves a noticeable EE advantage in the moderate QoS regime, demonstrating its capability to efficiently satisfy rate requirements through the joint utilization of DMA-based radiating elements and fluid antenna port selection. The substantial EE margin over both SDMA-THB benchmarks in the moderate-QoS regime further highlights the benefit of flexibly allocating the required rates between common and private streams. 

\begin{figure}[t]
    \centering
    \subfloat[]{%
        \includegraphics[width=0.22\textwidth]{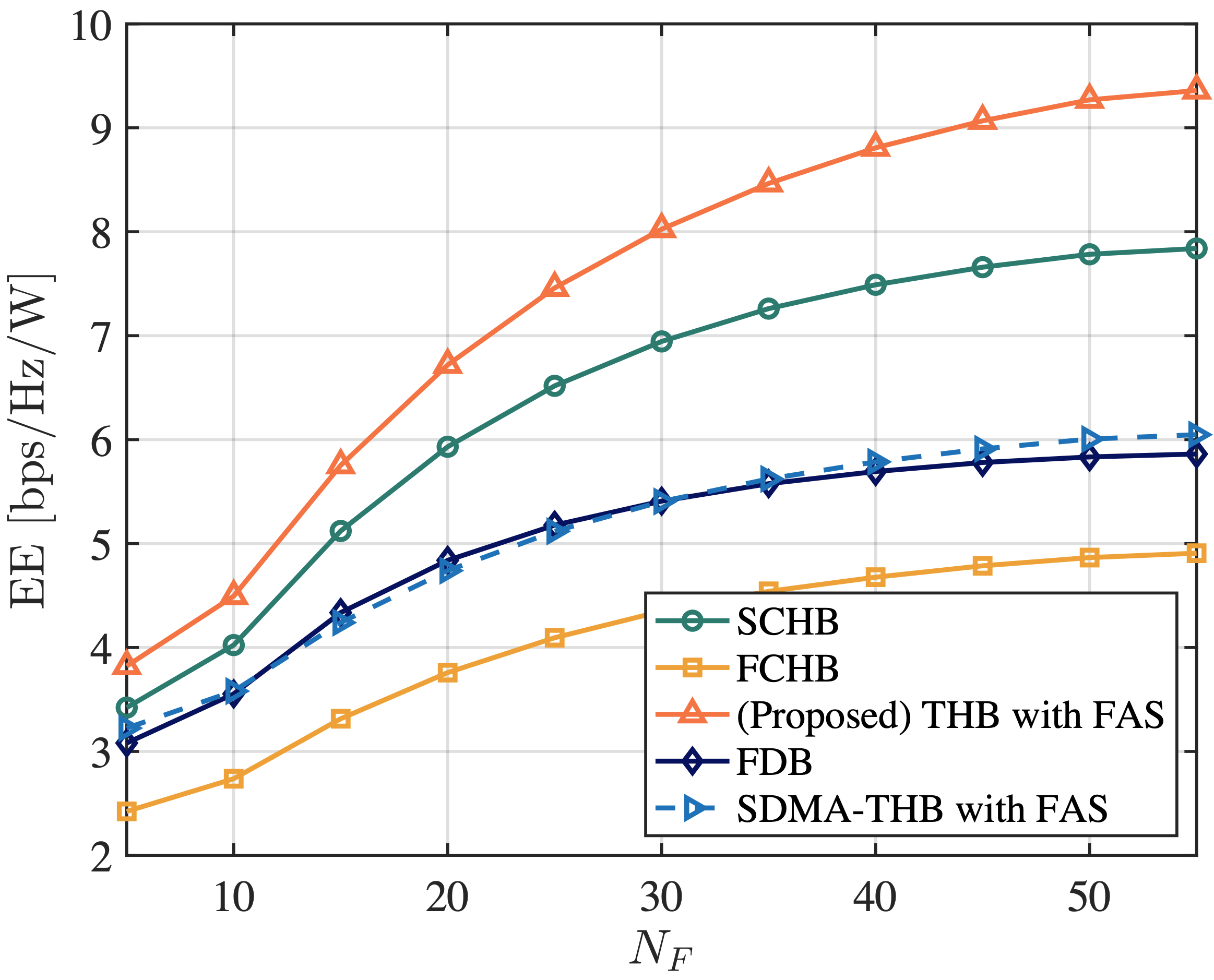}
        \label{fig_nf}%
    }
    \subfloat[]{%
        \includegraphics[width=0.22\textwidth]{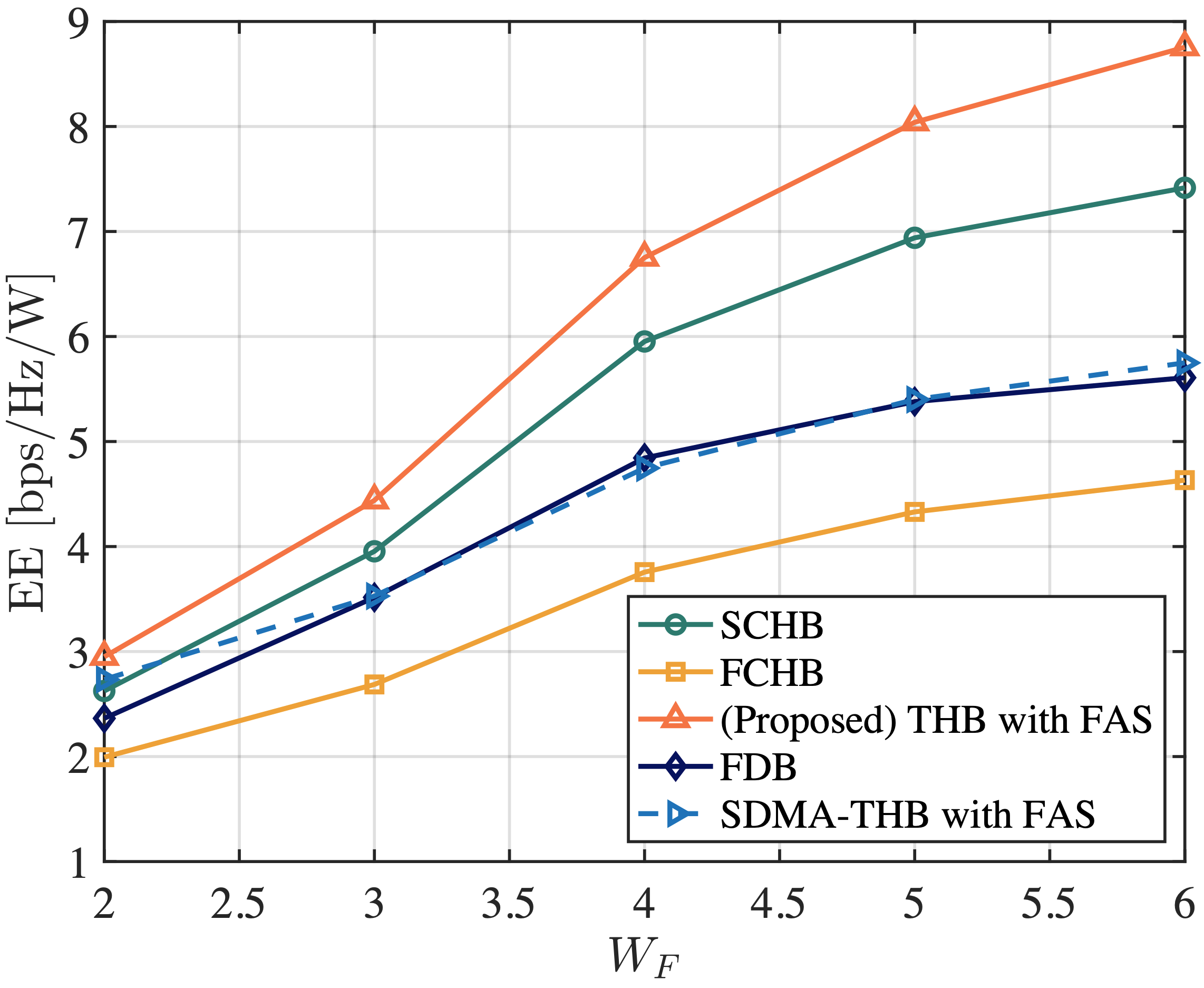}
        \label{fig_wf}%
    }
\caption{EE versus (a) $N_F$ and (b) $W_F$.}
    \label{fig_fas}
\end{figure}
Fig.~\ref{fig_fas} illustrates the EE performance with respect to $N_F$ and $W_F$. As shown in Fig.~\ref{fig_nf}, the EE of all schemes improves as $N_F$ increases due to the enhanced spatial diversity and increased port-selection opportunities offered by the FAS architecture. In particular, the proposed THB with FAS consistently achieves the highest EE over the entire range of $N_F$, demonstrating the effectiveness of jointly exploiting the tri-hybrid beamforming structure, RSMA, and fluid antenna capability. Moreover, the performance gain becomes more pronounced in the large-$N_F$ regime, since the proposed framework can more efficiently utilize the additional fluid ports. It can also be observed from Fig.~\ref{fig_wf} that increasing $W_F$ improves the EE by enlarging the effective spatial aperture of FAS, thereby enhancing the achievable spatial diversity gain. Consistent with the observations in Fig.~\ref{fig_nf}, the proposed THB with FAS maintains the best EE performance across all considered $W_F$, verifying that the proposed framework can more effectively exploit the additional spatial diversity enabled by larger $W_F$.

\begin{figure}[t]
    \centering
        \subfloat[]{%
        \includegraphics[width=0.16\textwidth]{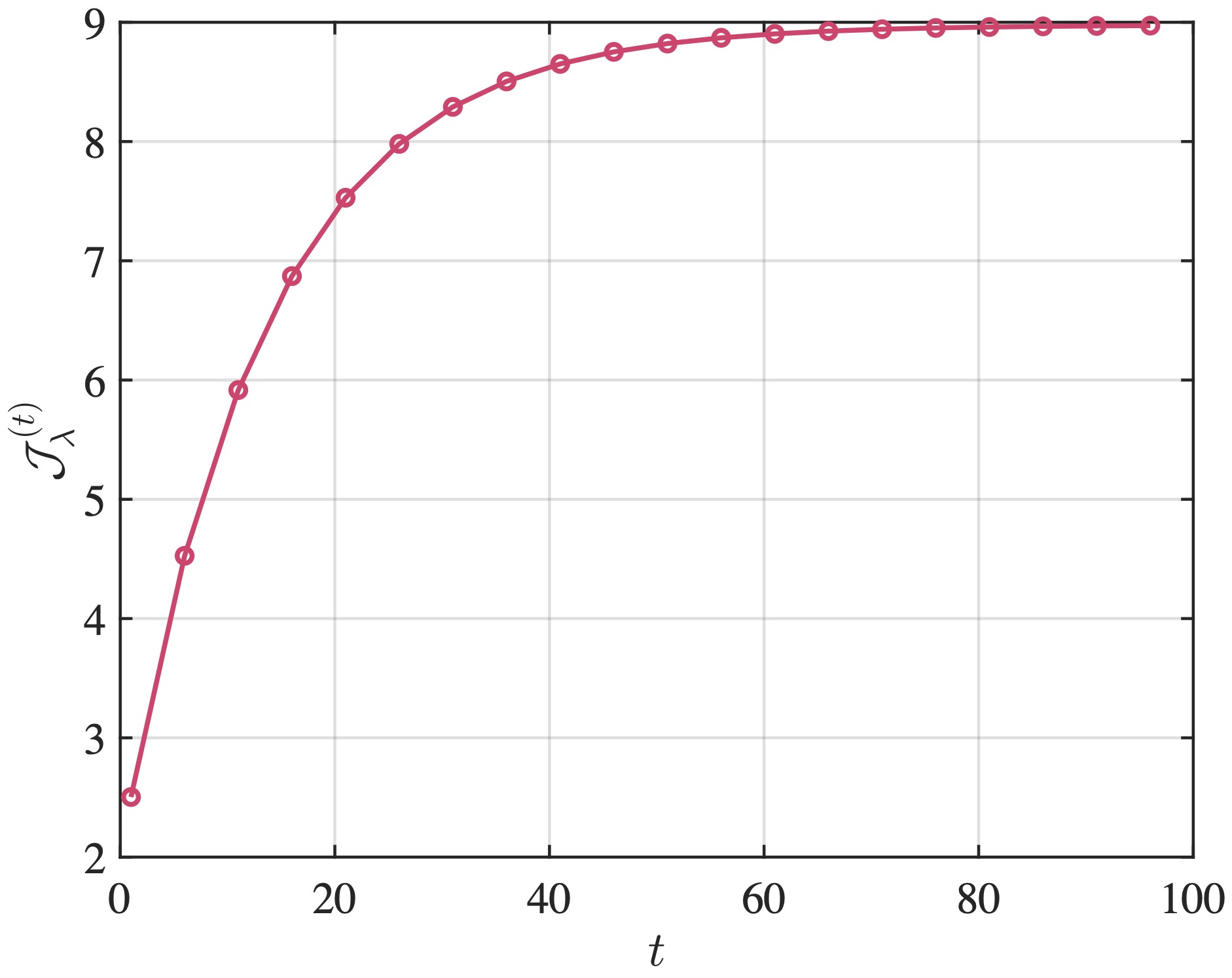}
        \label{fig_convao}%
    }
    \subfloat[]{%
        \includegraphics[width=0.16\textwidth]{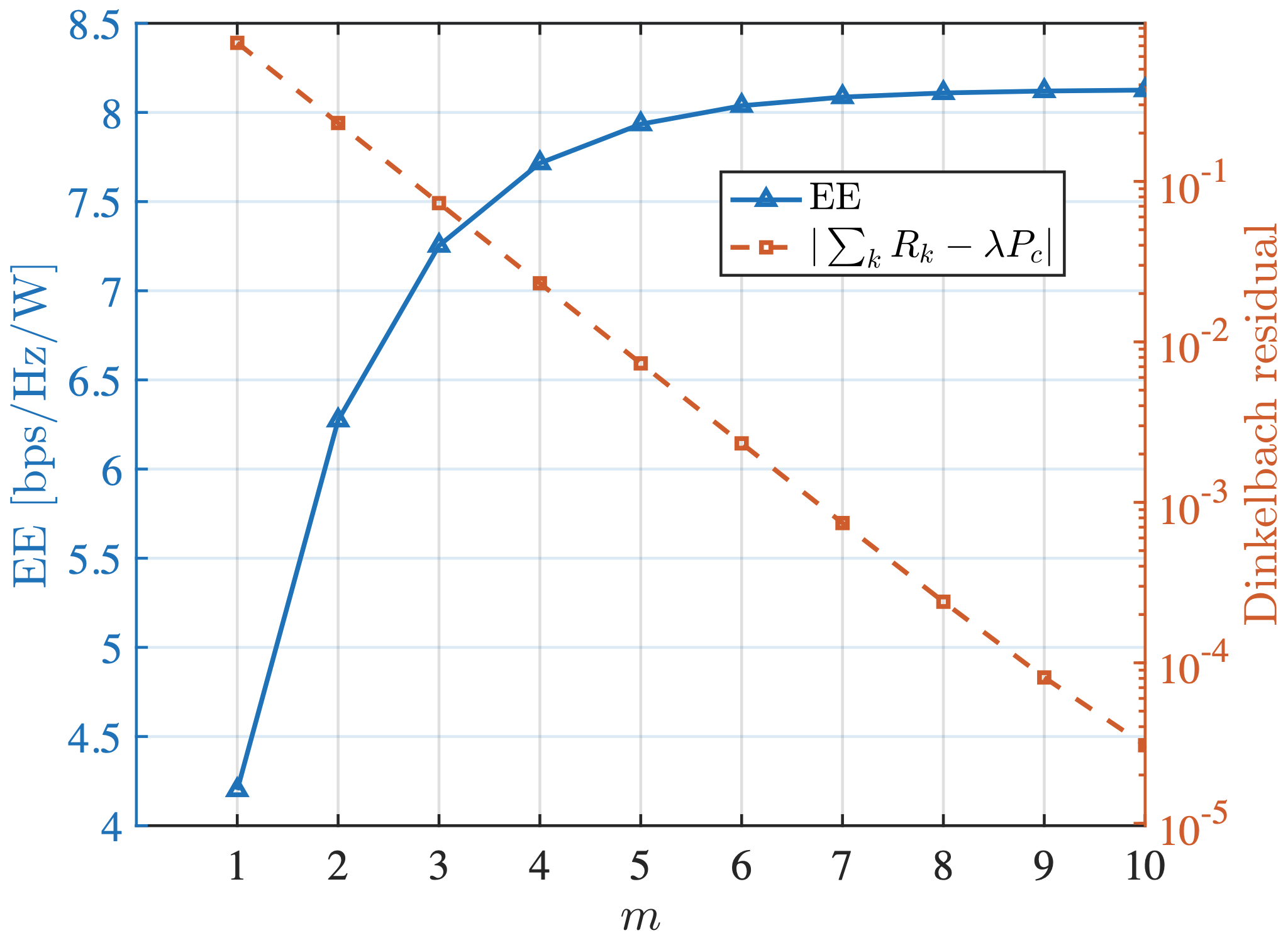}
        \label{fig_convd}%
    }
        \subfloat[]{%
        \includegraphics[width=0.16\textwidth]{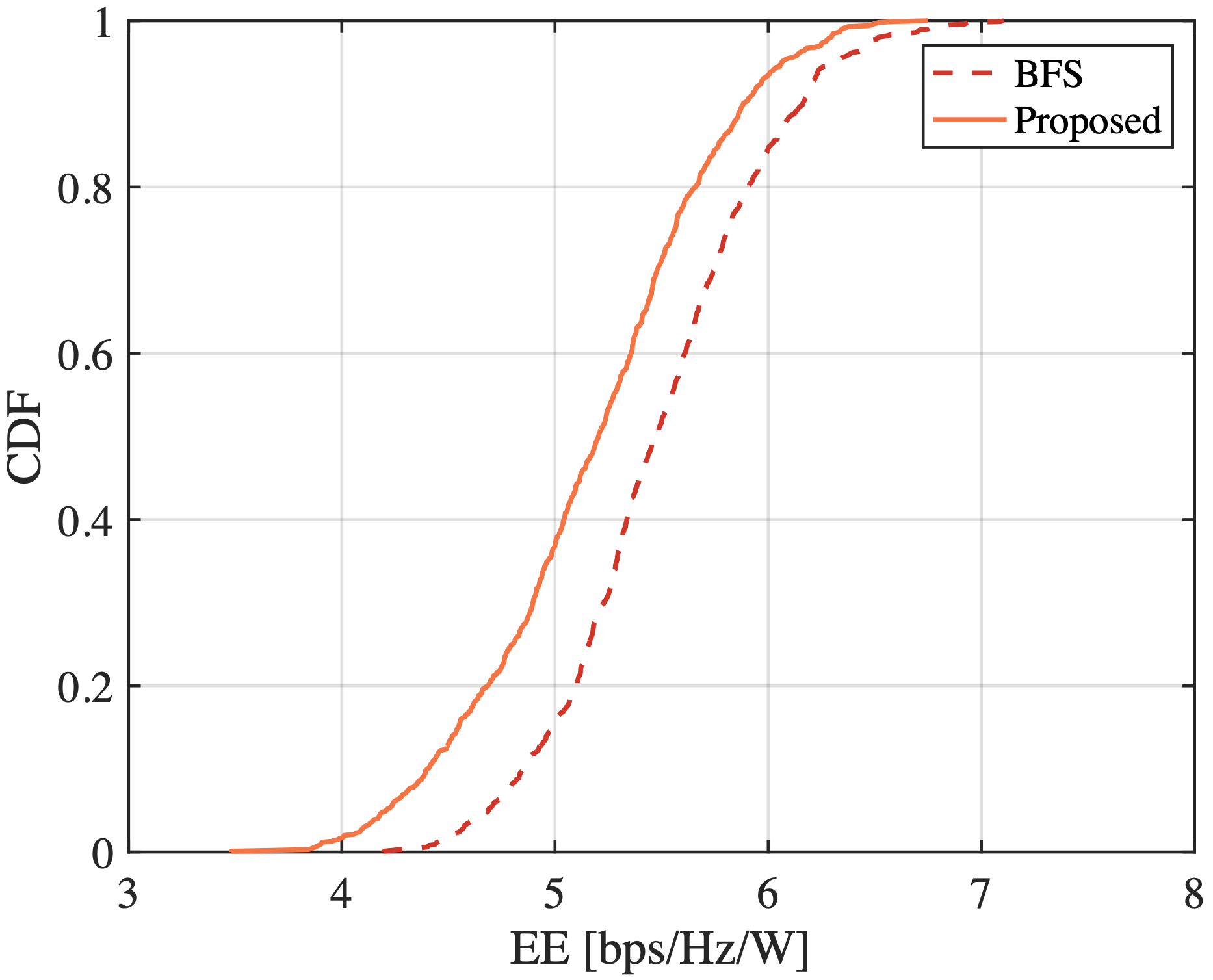}
        \label{fig_cdf}%
    }
\caption{Convergence behavior of the proposed framework: (a) $\mathcal J_{\lambda^{(m)}}^{(t)}$ versus $t$, and (b) EE and residual versus $m$, and (c) CDF of EE compared with BFS with $G=2, K_1=2, K_2=1, N_t=4, N_{\rm RF}=2, N_F=10$.}
    \label{fig_conv}
\end{figure}

Figs.~\ref{fig_convao} and~\ref{fig_convd} illustrates the convergence behavior of the proposed framework. As shown in Fig.~\ref{fig_convao}, $\mathcal J_{\lambda^{(m)}}^{(t)}$ monotonically increases and rapidly converges within a small $t$, demonstrating the stable convergence property of the proposed AO-based design. In particular, most of the EE improvement is achieved during the early iterations, while the objective gradually saturates afterward, indicating that the proposed surrogate optimization effectively captures the dominant optimization direction. Fig.~\ref{fig_convd} further presents the convergence behavior of the proposed whole Dinkelbach-AO framework. It can be observed that the achieved EE quickly converges, while the residual $|\sum_k R_k-\lambda P_c|$ approaches zero within only a few iterations. These results verify both the effectiveness and numerical stability of the proposed framework for solving the non-convex EE maximization problem.

Fig.~\ref{fig_cdf} illustrates the cumulative distribution function (CDF) of EE for the proposed framework and the brute-force search (BFS), which exhaustively evaluates all feasible variables and achieves the near-global optimum.
As observed in the figure, the proposed framework achieves EE very close to that of BFS, with approximately 7.27\% lower value, while achieving significantly improved computational scalability.

\section{Conclusion}
In this paper, we proposed an FAS-enabled RSMA with tri-hybrid beamforming to maximize EE in overloaded multi-user downlink systems. The proposed framework jointly exploits DMA-induced EM-domain tri-hybrid precoding at BS and variable block-correlation-based FAS port selection at users by structured Dinkelbach-AO approach, thereby enhancing EE and spatial diversity beyond conventional hybrid beamforming and FPA-based designs. Simulation results verified that the proposed framework consistently outperforms conventional benchmarks under various system settings, while maintaining stable convergence and robust EE performance. These results demonstrate that the integration of FAS and tri-hybrid beamforming is a promising and scalable transmission architecture for energy-efficient 6G multi-user communications.

\appendices
\section{Derivation of the explicit form of $\nabla_{\mathbf F^*}\Psi_{\epsilon}$}
\label{app:grad}
By letting $\frac{d[x]^+_{\epsilon}}{dx}=\frac{1}{1+\exp(-\epsilon x)}
\triangleq
s_{\epsilon}(x)$:
\begin{equation}
\label{nfp}
\begin{aligned}
\nabla_{\mathbf F^*}\Psi_{\epsilon}=&\nabla_{\mathbf F^*}R_p+
\rho_p
\sum_{k=1}^{K}
\tilde v_{p,k}
s_{\epsilon}(e_{p,k})
\nabla_{\mathbf F^*}R_{p,k}\\
&+\rho_c
\sum_{g=1}^{G}
\tilde v_{c,g}
s_{\epsilon}(e_{c,g})
\nabla_{\mathbf F^*}\tilde R_{c,g},
\end{aligned}
\end{equation}
where $e_{p,k}\triangleq
R_{{\rm th},k}
-
C_k
-
R_{p,k}$ and $e_{c,g}\triangleq
\sum_{k\in\mathcal K_g}C_k
-
\tilde R_{c,g}$. For explicit evaluation, define $\mathbf A_k
\triangleq
\bar{\mathbf h}_{k,u_k}
\bar{\mathbf h}_{k,u_k}^*
\in\mathbb C^{N_t\times N_t}$. Then, for any effective column $\mathbf w$ of $\mathbf F$, we have $|\bar{\mathbf h}_{k,u_k}^*\mathbf w|^2
=
\mathbf w^*\mathbf A_k\mathbf w$. For user $k\in\mathcal K_g$, define $S_{p,k}
\triangleq
\mathbf w_k^*\mathbf A_k\mathbf w_k$ and $I_{p,k}
\triangleq
\sum_{i\neq k}
\mathbf w_i^*\mathbf A_k\mathbf w_i
+
\sum_{j\neq g}
\mathbf w_{c,j}^*\mathbf A_k\mathbf w_{c,j}
+
\sigma_k^2$. Then, $ R_{p,k}
=
\log_2
\left(
\frac{S_{p,k}+I_{p,k}}{I_{p,k}}
\right)$, and the gradients are
\begin{equation}
\label{eq:grad_Rpk_desired}
\begin{cases}
\nabla_{\mathbf w_k^*}R_{p,k}
=
\frac{1}{\ln 2}
\frac{\mathbf A_k\mathbf w_k}{S_{p,k}+I_{p,k}},\\
\nabla_{\mathbf w_i^*}R_{p,k}
=
-\frac{1}{\ln 2}
\frac{S_{p,k}}
{(S_{p,k}+I_{p,k})I_{p,k}}
\mathbf A_k\mathbf w_i~(i\neq k),\\
\nabla_{\mathbf w_{c,g}^*}R_{p,k}
=
\mathbf 0,\\
\nabla_{\mathbf w_{c,j}^*}R_{p,k}
=
-\frac{1}{\ln 2}
\frac{S_{p,k}}
{(S_{p,k}+I_{p,k})I_{p,k}}
\mathbf A_k\mathbf w_{c,j}~( j\neq g).
\end{cases}
\end{equation}

Similarly, for common-stream decoding, define $S_{c,k}
\triangleq
\mathbf w_{c,g}^*\mathbf A_k\mathbf w_{c,g}$ and $I_{c,k}
\triangleq
\sum_{i=1}^{K}
\mathbf w_i^*\mathbf A_k\mathbf w_i
+
\sum_{j\neq g}
\mathbf w_{c,j}^*\mathbf A_k\mathbf w_{c,j}
+
\sigma_k^2$. Then, $R_{c,k}
=
\log_2
\left(
\frac{S_{c,k}+I_{c,k}}{I_{c,k}}
\right)$:
\begin{equation}
\label{eq:grad_Rck_private_interf}
\begin{cases}
\nabla_{\mathbf w_i^*}R_{c,k}
=
-\frac{1}{\ln 2}
\frac{S_{c,k}}
{(S_{c,k}+I_{c,k})I_{c,k}}
\mathbf A_k\mathbf w_i~( i\in\mathcal K),\\
\nabla_{\mathbf w_{c,g}^*}R_{c,k}
=
\frac{1}{\ln 2}
\frac{\mathbf A_k\mathbf w_{c,g}}
{S_{c,k}+I_{c,k}},\\
\nabla_{\mathbf w_{c,j}^*}R_{c,k}
=
-\frac{1}{\ln 2}
\frac{S_{c,k}}
{(S_{c,k}+I_{c,k})I_{c,k}}
\mathbf A_k\mathbf w_{c,j}~(j\neq g).
\end{cases}
\end{equation}
Hence, since $ \nabla_{\mathbf F^*}R_p
=
\sum_{k=1}^{K}
\nabla_{\mathbf F^*}R_{p,k}$ by definition and $ \nabla_{\mathbf F^*}\tilde R_{c,g}
=
\sum_{k\in\mathcal K_g}
\omega_{g,k}
\nabla_{\mathbf F^*}R_{c,k}$, where $\omega_{g,k}
=
\frac{
\exp(-\alpha R_{c,k})
}{
\sum_{i\in\mathcal K_g}
\exp(-\alpha R_{c,i})
}$, and each $\nabla_{\mathbf F^*}R_{p,k}$ and $\nabla_{\mathbf F^*}R_{c,k}$ are formed by stacking~\eqref{eq:grad_Rpk_desired} and~\eqref{eq:grad_Rck_private_interf}, respectively.

\section{RCG-based optimization for the update of $\mathbf F_{\rm RF}$}
\label{app:rcg}
Let the objective function of~\eqref{prob:frf_update_manifold} be denoted by $g_o(\mathbf F_{\rm RF})$:
\begin{equation}
\label{eq:frf_obj_trace_expansion}
\begin{aligned}
g_o(\mathbf F_{\rm RF})
=&
\mathrm{tr}
\left[
\left(
\mathbf F_{\rm FD}^{(t)}
-
\mathbf F_{\rm RF}\mathbf F_{\rm BB}^{(t+1)}
\right)
\left(
\mathbf F_{\rm FD}^{(t)}
-
\mathbf F_{\rm RF}\mathbf F_{\rm BB}^{(t+1)}
\right)^*
\right]
\\
&+
\mu
\mathrm{tr}
\left(
\mathbf F_{\rm DMA}
\mathbf F_{\rm RF}
\mathbf F_{\rm BB}^{(t+1)}
\mathbf F_{\rm BB}^{(t+1)*}
\mathbf F_{\rm RF}^*
\mathbf F_{\rm DMA}^*
\right)
\\
=&
\mathrm{tr}
\left(
\mathbf M
\mathbf F_{\rm RF}
\mathbf C
\mathbf F_{\rm RF}^*
\right)
-
2\Re
\left\{
\mathrm{tr}
\left(
\mathbf F_{\rm FD}^{(t)*}
\mathbf F_{\rm RF}
\mathbf F_{\rm BB}^{(t+1)}
\right)
\right\}
\\
&+{\rm const.},
\end{aligned}
\end{equation}
where ${\rm const.}$ denotes the terms independent of $\mathbf F_{\rm RF}$ herein, $\mathbf C
\triangleq
\mathbf F_{\rm BB}^{(t+1)}
\mathbf F_{\rm BB}^{(t+1)*}
\in\mathbb C^{N_{\rm RF}\times N_{\rm RF}}$ and  $\mathbf M
\triangleq
\mathbf I_{N_t}
+
\mu
\mathbf F_{\rm DMA}^*
\mathbf F_{\rm DMA}
\in\mathbb C^{N_t\times N_t}$. Therefore, the Euclidean gradient of $g_o$ with respect to $\mathbf F_{\rm RF}^*$ is
\begin{equation}
\label{eq:frf_euclidean_gradient}
\mathbf G_{\rm RF}
\triangleq
\nabla_{\mathbf F_{\rm RF}^*}g_o
=
\mathbf M
\mathbf F_{\rm RF}
\mathbf C
-
\mathbf F_{\rm FD}^{(t)}
\mathbf F_{\rm BB}^{(t+1)*}.
\end{equation}
Since $\mathbf F_{\rm RF}$ has a block-diagonal structure, only the entries associated with the sub-connected structure are optimized. Let $\mathcal A$ denote the set of block-diagonal matrices with the same structure as $\mathbf F_{\rm RF}$, and define the block-diagonal projection as $\mathcal P_{\mathcal A}(\mathbf Z)
\triangleq
\mathrm{blkdiag}
\left(
\mathbf z_1,
\cdots,
\mathbf z_{N_{\rm RF}}
\right)$, where $\mathbf z_r\in\mathbb C^{N_{\rm sub}\times 1}$ denotes the subvector of $\mathbf Z$ corresponding to the $r$th RF subarray. The effective Euclidean gradient over $\mathcal A$ is then $\bar{\mathbf G}_{\rm RF}=\mathcal P_{\mathcal A}
\left(
\mathbf G_{\rm RF}
\right)$. The tangent space of $\mathcal F_{\rm RF}$ at $\mathbf F_{\rm RF}$ is given by $\mathcal T_{\mathbf F_{\rm RF}}\mathcal F_{\rm RF}
=
\left\{
\mathbf Z\in\mathcal A:
\Re
\left\{
\mathbf Z\odot \mathbf F_{\rm RF}^*
\right\}
=
\mathbf 0
\right\}$. Accordingly, the Riemannian gradient is obtained by projecting $\bar{\mathbf G}_{\rm RF}$ onto $\mathcal T_{\mathbf F_{\rm RF}}\mathcal F_{\rm RF}$:
\begin{equation}
\label{eq:frf_riemannian_gradient}
\mathbf R
\triangleq
\mathrm{grad}_{\mathbf F_{\rm RF}}g_o
=
\mathcal P_{\mathbf F_{\rm RF}}
\left(
\bar{\mathbf G}_{\rm RF}
\right),
\end{equation}
where $\mathcal P_{\mathbf F_{\rm RF}}$ is the projection onto $\mathcal T_{\mathbf F_{\rm RF}}\mathcal F_{\rm RF}$: $\mathcal P_{\mathbf F_{\rm RF}}(\mathbf Z)
\triangleq
\mathcal P_{\mathcal A}
\left(
\mathbf Z
-
\Re
\left\{
\mathbf Z\odot\mathbf F_{\rm RF}^*
\right\}
\odot
\mathbf F_{\rm RF}
\right)$.

Let $q$ denote the RCG iteration index. We initialize
\begin{equation}
\label{rcgp}
\mathbf F_{\rm RF}^{[0]}
=
\mathbf F_{\rm RF}^{(t)},
~
\mathbf R^{[0]}
=
\mathrm{grad}_{\mathbf F_{\rm RF}^{[0]}}g_o,
~
\mathbf D^{[0]}
=
-\mathbf R^{[0]}.
\end{equation}
At the $q$th RCG iteration, the step size $\tau_q$ is determined by Armijo backtracking~\cite{arpo}. Starting from $\tau_q=\tau_0$, we repeatedly set $\tau_q\leftarrow\rho\tau_q$ with $\rho\in(0,1)$ until
\begin{equation}
\label{eq:frf_armijo_condition}
g_o
\left(
\mathcal R_{\mathbf F_{\rm RF}^{[q]}}
\left(
\tau_q\mathbf D^{[q]}
\right)
\right)
\le
g_o
\left(
\mathbf F_{\rm RF}^{[q]}
\right)
+
c\tau_q
\Re
\left\{
\left\langle
\mathbf R^{[q]},
\mathbf D^{[q]}
\right\rangle
\right\},
\end{equation}
where $c\in(0,1)$. The retraction onto $\mathcal F_{\rm RF}$ is defined as $\mathcal R_{\mathbf F_{\rm RF}}(\mathbf Z)
\triangleq
\mathcal P_{\mathcal A}
\left(
\exp
\left(
j\arg
\left(
\mathbf F_{\rm RF}
+
\mathbf Z
\right)
\right)
\right)$, where the exponential and angle operations are performed element-wise. Thus, $\mathbf F_{\rm RF}$ is updated as $\mathbf F_{\rm RF}^{[q+1]}
=
\mathcal R_{\mathbf F_{\rm RF}^{[q]}}
\left(
\tau_q\mathbf D^{[q]}
\right)$. Note that $\mathbf F_{\rm RF}^{[q+1]}$ always preserves the block-diagonal structure and the unit-modulus constraint. If the transmit-power constraint is violated after the retraction, the Armijo backtracking is continued until both~\eqref{eq:frf_armijo_condition} and $\left\|
\mathbf F_{\rm DMA}
\mathbf F_{\rm RF}^{[q+1]}
\mathbf F_{\rm BB}^{(t+1)}
\right\|_F^2
\le
P_{\max}$ are satisfied.

After obtaining $\mathbf F_{\rm RF}^{[q+1]}$, $\mathbf R^{[q+1]}$ is computed as $ \mathbf R^{[q+1]}=\mathrm{grad}_{\mathbf F_{\rm RF}^{[q+1]}}g_o$. Thereafter, since $\mathbf R^{[q+1]}$ and $\mathbf D^{[q]}$ lie in different tangent spaces,
$\mathcal T_{\mathbf F_{\rm RF}^{[q+1]}}\mathcal F_{\rm RF}$
and
$\mathcal T_{\mathbf F_{\rm RF}^{[q]}}\mathcal F_{\rm RF}$,
respectively, vector transport is required to combine them. For $\mathcal F_{\rm RF}$, we adopt the projection-based vector transport~\cite{Rieman2}: $\mathcal T_{\mathbf X\rightarrow\mathbf Y}(\mathbf Z)
\triangleq
\mathcal P_{\mathbf Y}
\left(
\mathcal P_{\mathcal A}(\mathbf Z)
\right)~(\mathbf Z\in
\mathcal T_{\mathbf X}\mathcal F_{\rm RF})$. The Polak-Ribiere parameter is then given by~\cite{arpo}: $\beta_{\rm PR}^{[q+1]}
=
\frac{
\Re
\left\{
\left\langle
\mathbf R^{[q+1]},
\mathbf R^{[q+1]}
-
\mathcal T_{\mathbf F_{\rm RF}^{[q]}\rightarrow\mathbf F_{\rm RF}^{[q+1]}}
\left(
\mathbf R^{[q]}
\right)
\right\rangle
\right\}
}{
\left\|
\mathbf R^{[q]}
\right\|_F^2
}$. Accordingly, the search direction is updated as
\begin{equation}
\label{eq:frf_rcg_direction}
\mathbf D^{[q+1]}
=
-\mathbf R^{[q+1]}
+
\beta_{\rm PR}^{[q+1]}
\mathcal T_{\mathbf F_{\rm RF}^{[q]}\rightarrow\mathbf F_{\rm RF}^{[q+1]}}
\left(
\mathbf D^{[q]}
\right).
\end{equation}
\bibliographystyle{IEEEtran}
\bibliography{IEEEexample}

\end{document}